\documentclass[aps,prd,10pt,twocolumn,floatfix,nofootinbib,longbibliography,superscriptaddress]{revtex4-2}

\usepackage[T1]{fontenc}
\usepackage{amsmath,amssymb,bm,mathtools}
\usepackage{graphicx}
\usepackage{booktabs}
\usepackage{array}
\usepackage{dcolumn}
\usepackage{xcolor}
\usepackage{hyperref}
\usepackage{microtype}
\usepackage{orcidlink}
\hypersetup{
  colorlinks=true,
  linkcolor=blue,
  citecolor=blue,
  urlcolor=blue
}

\newcommand{\dd}{\mathrm{d}}

\begin{document}

\title{Reflection Suppression by Sponge Layers in Time-Domain Evolution of Black Hole Perturbations}

\author{Yang Guo\,\orcidlink{0000-0002-3972-9945}}
\email{phys.guoyang@gmail.com}
\affiliation{Department of Physics, Xinzhou Normal University, Xinzhou, Shanxi 034000, China}
\author{Yan-Gang Miao}
\email{miaoyg@nankai.edu.cn}
\affiliation{School of Physics, Nankai University, Tianjin 300071, China}

\begin{abstract}
We study a spatially varying Sponge layer for reducing artificial boundary reflections in time-domain evolutions of black-hole gravitational perturbations. The Regge--Wheeler equation remains unchanged in the physical region, while a damping term with a fifth-degree smoothstep profile is introduced near the computational boundary. We investigate how the finite computational domain and the Sponge layer affect wave propagation and the resulting signals in the physical region. The numerical results show that the wave-packet amplitude and energy decrease as the perturbation propagates into the Sponge region, demonstrating the attenuation produced by the damping layer. A characteristic decomposition of the observer waveform further demonstrates that the Sponge layer strongly suppresses delayed boundary reflections. The suppression depends on both the damping strength and the transition width. Three-resolution calculations yield an observed convergence order close to four. Furthermore, these results demonstrate that a spatially varying Sponge layer provides an effective approach to  suppressing artificial boundary reflections in time-domain evolution of black-hole perturbations. 
\end{abstract}

\maketitle

\setcounter{tocdepth}{2}
\tableofcontents

\section{Introduction}
\label{sec:introduction}

The time-domain evolution of black-hole perturbations provides a direct description of their dynamical response, from the initial transient and quasinormal-mode (QNM) ringing to the late-time tail.  These features are important for understanding black-hole dynamics and the gravitational-wave signals associated with perturbed black holes
\cite{Vishveshwara1970,GundlachPricePullin1994,KokkotasSchmidt1999,Nollert1999,BertiCardosoStarinets2009,KonoplyaZhidenko2011}.
In numerical calculations, however, the spatial domain must be
restricted to a finite interval. An outgoing wave can reach an
artificial boundary, generate a reflected signal, and propagate back
into the computational domain. The returning signal may then
contaminate the waveform extracted at an observation point~\cite{Berti2026,ClaytonEngquist1977}. This
effect is particularly relevant at late times, when the physical
signal has decayed and a relatively small reflected contribution may
become noticeable.

A variety of methods have been developed to reduce artificial
reflections at computational boundaries~\cite{KahanaSmithTurkelTsynkov2022,Ma2025CCM,SunMaScheelTeukolsky2026}. Early absorbing boundary conditions were formulated for acoustic and elastic wave equations
\cite{Reynolds1978}. Another approach is to attenuate the wave field inside a buffer region near the edge of the computational domain. Cerjan et al. introduced a non-reflecting
treatment based on progressive damping of the numerical wave field
\cite{Cerjan1985}. Spatially varying absorptive terms were also
studied directly in wave equations
\cite{CompaniTabrizi1986,KosloffKosloff1986,Sochacki1987}.
Subsequent work considered different damping profiles and hybrid
absorbing schemes for acoustic and elastic wave propagation
\cite{LiuSen2010,LiuSen2012,Dolci2022}. These approaches are
commonly associated with sponge or damping layers, although their
specific damping equations and numerical implementations may differ.
Perfectly matched layers (PMLs) provide another class of absorbing
methods. They were introduced for electromagnetic waves by
B\'erenger and later developed for other wave systems, including
seismic wave propagation
\cite{Berenger1994,KomatitschMartin2007}.

Artificial boundary effects have also been investigated in
black-hole perturbation and gravitational-wave calculations.
Radiation boundary kernels have been developed for time-domain wave
propagation on Schwarzschild backgrounds
\cite{Lau2004JCP,Lau2004CQG}, while absorbing boundary conditions
have been studied in numerical simulations of gravitational waves
\cite{NovakBonazzola2004,AllenEtAl2004,BuchmanEtAl2024}. Rinne, Lindblom, and Scheel compared several
outer-boundary treatments for the generalized-harmonic formulation
of the Einstein equations, including constraint-preserving
conditions, Sommerfeld conditions, spatial compactification, and a
Sponge layer
\cite{RinneLindblomScheel2007}. In their Sponge implementation,
a spatially localized damping term with a Gaussian radial profile
was added to the evolution system. Their results showed that
waveform differences were relatively small during the early
evolution, whereas reflected signals became more significant at
later times as outgoing radiation interacted with the damping
region. The late-time reflections in the Sponge calculation could
reach amplitudes comparable to those obtained with Sommerfeld
boundary conditions. This result indicates that the introduction of a
damping layer alone does not guarantee effective absorption. Its
effect on the returning signal and on the physical fields must be
examined within the particular evolution system and numerical
implementation.

In this work, we investigate a spatially varying Sponge layer in
the time-domain evolution of axial gravitational perturbations of
a Schwarzschild black hole governed by the Regge--Wheeler equation
\cite{ReggeWheeler1957,MartelPoisson2005}. The damping term is
introduced near the left boundary of a finite computational
domain, with the Sponge region defined in the tortoise coordinate
$r_*$. The damping coefficient increases smoothly from zero across
a transition region and reaches a constant value in the fully
damped part of the layer. The Regge--Wheeler potential and the
evolution equation in the undamped physical region remain
unchanged. This setup allows us to follow the propagation of the
master perturbation field and examine the returning signal at a
fixed observer location.

We first identify boundary-induced signals in undamped
finite-domain evolutions. By varying the position of the left
boundary, we examine the change in the arrival time of the
reflected signal and compare it with the expected round-trip
propagation time. We then follow the wave packet as it enters and
propagates through the Sponge region, examining the decrease in
its amplitude and energy. At the observer, incident and reflected
contributions are separated using local characteristic variables,
so that early and delayed reflected signals can be considered
separately. We further investigate how the damping strength and
the width of the transition region affect these reflected
components. Finally, waveform differences across three numerical resolutions are used to estimate the convergence order.

The numerical results show that displacing the left boundary changes the arrival time of the reflected signal in agreement with the expected round-trip propagation time. The wave packet is attenuated as it propagates through the Sponge region. For the representative Sponge parameters considered in detail, the delayed reflected characteristic-energy ratio is reduced by approximately $99.999858\%$ relative to the corresponding undamped evolution. The early and delayed reflected components, however, exhibit different dependences on the Sponge parameters. The three-resolution study yields an observed refinement order close to four for the configurations examined. The joint parameter study further shows that the reflected characteristic energy varies substantially across the parameter range, while the relative difference between the medium- and fine-resolution waveforms remains within a comparatively narrow range. These results demonstrate that substantial suppression of delayed boundary reflections can be achieved while maintaining consistent grid-convergence behavior in the observer waveform over the parameter range considered.

This paper is organized as follows. In Sec.~\ref{sec:numerical}, we introduce the perturbation equation, the Sponge profile, the initial data, and the numerical evolution scheme, including the waveform extraction procedure. We then study the effects of finite computational boundaries and the dependence of reflected signals on the boundary location in Sec.~\ref{sec:boundary}. In Sec.~\ref{sec:suppression}, we investigate wave propagation through the Sponge region and the suppression of reflected signals, focusing on the effects of the damping strength and transition width. We next study convergence of the observer waveforms using three numerical resolutions in Sec.~\ref{sec:grid_reflection_comparison}. Finally, we  conclude our paper in Sec.~\ref{sec:conclusion}.

\section{Numerical Framework}
\label{sec:numerical}

\subsection{Perturbation equation}

We consider axial gravitational perturbations of a Schwarzschild black
hole. Throughout this work, geometrized units $G=c=1$ are adopted, and
$M$ denotes the black-hole mass. The tortoise coordinate is defined by
\begin{equation}
  r_*=r+2M\ln\left(\frac{r}{2M}-1\right),
  \label{eq:tortoise}
\end{equation}
which maps the event horizon and spatial infinity to
$r_*\rightarrow-\infty$ and $r_*\rightarrow+\infty$, respectively~\cite{ReggeWheeler1957,Chandrasekhar1983}.
The axial gravitational perturbation is governed by the
Regge--Wheeler equation~\cite{ReggeWheeler1957,MartelPoisson2005},
\begin{equation}
  \frac{\partial^2\Psi}{\partial t^2}
  -\frac{\partial^2\Psi}{\partial r_*^2}
  +V_\ell(r)\Psi=0,
  \label{eq:rw}
\end{equation}
where the effective potential is
\begin{equation}
  V_\ell(r)=\left(1-\frac{2M}{r}\right)
  \left[\frac{\ell(\ell+1)}{r^2}-\frac{6M}{r^3}\right].
  \label{eq:rwpotential}
\end{equation}
Here $\Psi(t,r_*)$ is the master perturbation variable and $\ell$ is the
multipole number. Unless otherwise stated, the baseline model uses
$M=1$ and $\ell=2$.

To attenuate perturbation approaching the left edge of the finite
computational domain, we introduce a position-dependent damping term.
Adding a term proportional to the first time derivative, we obtain
\begin{equation}
  \frac{\partial^2\Psi}{\partial t^2}
  -\frac{\partial^2\Psi}{\partial r_*^2}
  +V_\ell(r)\Psi
  +\gamma(r_*)\frac{\partial\Psi}{\partial t}=0.
  \label{eq:spongewave}
\end{equation}
The undamped Regge--Wheeler equation is recovered when
$\gamma(r_*)=0$. Introducing the auxiliary variable
\begin{equation}
  \Pi(t,r_*)=\frac{\partial\Psi}{\partial t},
\end{equation}
Eq.~\eqref{eq:spongewave} can equivalently be written as
\begin{align}
  \frac{\partial\Psi}{\partial t}&=\Pi,
  \label{eq:firstorder1}\\
  \frac{\partial\Pi}{\partial t}
  &=\frac{\partial^2\Psi}{\partial r_*^2}
    -V_\ell(r)\Psi-\gamma(r_*)\Pi.
  \label{eq:firstorder2}
\end{align}
The damping term is a numerical absorbing mechanism of the type used
in continuous sponge-layer formulations~\cite{Sochacki1987,KosloffKosloff1986}.
In the notation of Sochacki et al., the coefficient of the first time
derivative is written as $2A$; here it is denoted by $\gamma(r_*)$ and
adapted to the one-dimensional Regge--Wheeler equation. It does not modify
the Schwarzschild background geometry or the Regge--Wheeler potential.
In the present study, the potential is the standard, unwindowed
Regge--Wheeler potential in Eq.~\eqref{eq:rwpotential}. In particular,
we do not multiply it by an additional spatial window function to truncate the effective potential~\cite{Svyatkovskyy2026}.  The solver used for this study must evaluate Eq.~\eqref{eq:rwpotential}
directly. This choice keeps the potential specified in the manuscript
identical to the one used in the evolution equations.

\subsection{Sponge profile}

We place the Sponge layer next to the left boundary of the computational
domain, which corresponds to the horizon direction in tortoise
coordinates. Let $r_{\mathrm{in}}^*$ denote the inner edge of the layer
 which means that the edge adjoining the undamped physical region, and let $w$ be its
width. We define the dimensionless transition coordinate
\begin{equation}
  q(r_*)=\operatorname{clip}\left(
  \frac{r_{\mathrm{in}}^*-r_*}{w},0,1\right),
  \label{eq:qprofile}
\end{equation}
where $\operatorname{clip}(x,0,1)$ restricts its argument to the interval
$[0,1]$. The damping coefficient is prescribed by a fifth-degree smoothstep
polynomial~\cite{Perlin2002}. It is used here
as a spatial damping profile, 
\begin{equation}
  \gamma(r_*)=\gamma_0 S(q),\qquad
  S(q)=6q^5-15q^4+10q^3,
  \label{eq:spongeprofile}
\end{equation}
where $\gamma_0$ is the maximum damping strength. The general idea of
letting the damping coefficient rise from zero across an absorbing region
is inherited from sponge layer methods~\cite{Sochacki1987}. The particular
quintic function and the clipped coordinate $q$ are specified in this
work. Thus, $\gamma=0$ in the physical region outside the layer, the
damping increases smoothly across the transition region, and
$\gamma=\gamma_0$ in the fully damped part of the layer.
The smoothstep function satisfies
\begin{equation}
	\begin{aligned}
		S(0)&=0,\quad S(1)=1,\\
	S'(0)&=S'(1)=S''(0)=S''(1)=0.
	\end{aligned}
\end{equation}
Consequently, the damping profile and its first two spatial derivatives
match continuously to the constant profiles at both ends of the
transition. The parameters $\gamma_0$, $w$, and $r_{\mathrm{in}}^*$
control the maximum damping strength, the transition
width, and the location of the Sponge layer, respectively.

\subsection{Initial data and waveform extraction}

We prescribe a Gaussian-modulated pulse as the initial perturbation
\begin{equation}
  \Psi(0,r_*)=A\exp\left[-\frac{(r_*-r_0^*)^2}{2\sigma^2}\right]
  \cos\left[\nu(r_*-r_0^*)\right],
  \label{eq:initialpsi}
\end{equation}
where $A$, $r_0^*$, $\sigma$, and $\nu$ denote the amplitude, central
position, width, and modulation wave-number, respectively. Localized
initial pulses are commonly used in time-domain studies of black-hole
perturbations~\cite{Vishveshwara1970,GundlachPricePullin1994}.

The initial velocity is chosen as
\begin{equation}
  \Pi(0,r_*)=+\frac{\partial\Psi(0,r_*)}{\partial r_*},
  \label{eq:initialpi}
\end{equation}
which corresponds to a left moving packet in the local free-wave
approximation~\cite{LeVeque2007}. On the uniform grid, the derivative in
Eq.~\eqref{eq:initialpi} is calculated with a fourth-order finite-difference
operator in the interior, with a consistent one-sided closure near the
grid endpoints. Finite-difference formulas of prescribed order can be
constructed systematically for uniform and nonuniform grids~\cite{Fornberg1988,LeVeque2007}.

The waveform is extracted at a fixed observer location
$r_*=r_{\mathrm{obs}}^*$,
\begin{equation}
  \Psi_{\mathrm{obs}}(t)=\Psi(t,r_{\mathrm{obs}}^*).
  \label{eq:observer}
\end{equation}
When the observer does not coincide with a grid point, we use four-point
Lagrange interpolation~\cite{Davis1975}. For four neighboring grid nodes $r_{*,j}$ and their field values $\Psi_j(t)$, the interpolated waveform is
\begin{equation}
  \Psi_{\mathrm{obs}}(t)=\sum_{j=0}^{3}\Psi_j(t)\,L_j(r_{\mathrm{obs}}^*),
  \quad
  L_j(x)=\prod_{\substack{m=0\\m\ne j}}^{3}
  \frac{x-r_{*,m}}{r_{*,j}-r_{*,m}}.
  \label{eq:lagrange}
\end{equation}


\subsection{Numerical evolution scheme}

We use the method of lines, in which  the spatial coordinate is discretized,
while time remains continuous, yielding a system of ordinary differential
equations~\cite{LeVeque2007}. On a uniform tortoise-coordinate grid,
\begin{equation}
 r_{*,i}=r_{\min}^*+i\Delta r_*,
 \qquad i=0,1,\ldots,N-1,
  \label{eq:spatialgrid}
\end{equation}
where $N$ is the number of grid points and $\Delta r_*$ is the grid
spacing. We denote the grid functions by $\Psi_i(t)$ and $\Pi_i(t)$,
and define $V_i=V_\ell[r(r_{*,i})]$ and
$\gamma_i=\gamma(r_{*,i})$.
The first spatial derivative used to calculate the initial velocity
 is approximated in the interior by
\begin{equation}
  D_{r_*}^{(4)}\Psi_i=
  \frac{\Psi_{i-2}-8\Psi_{i-1}+8\Psi_{i+1}-\Psi_{i+2}}
       {12\Delta r_*}.
  \label{eq:fourthfirst}
\end{equation}
The second spatial derivative is approximated by the
fourth-order centered stencil
\begin{equation}
  D_{r_*r_*}^{(4)}\Psi_i
  =
  \frac{-\Psi_{i+2}+16\Psi_{i+1}-30\Psi_i
  +16\Psi_{i-1}-\Psi_{i-2}}{12(\Delta r_*)^2},
  \label{eq:fourthsecond}
\end{equation}
Both formulas are fourth-order accurate for sufficiently smooth
fields~\cite{Fornberg1988,LeVeque2007}. The semi-discrete equations therefore take the form
\begin{align}
  \frac{\dd\Psi_i}{\dd t}&=\Pi_i,
  \label{eq:semidiscrete1}\\
  \frac{\dd\Pi_i}{\dd t}
  &=D_{r_*r_*}^{(4)}\Psi_i
    -V_i\Psi_i-\gamma_i\Pi_i.
  \label{eq:semidiscrete2}
\end{align}
The centered formulas are used only at points where all required
grid points lie inside the computational domain. Near the endpoints
and their neighboring grid points, one-sided fourth-order
finite-difference closures are used.

We integrate the resulting equations in time using the classical
fourth-order Runge--Kutta method (RK4)
~\cite{Kutta1901,Butcher1963}. The damping term $-\gamma_i\Pi_i$
is included at every intermediate RK4 stage, rather than being
applied separately after each time step.

The grid spacing $\Delta r_*$, time step $\Delta t$, and Courant–Friedrichs–Lewy (CFL) number are specified for each numerical experiment. Their effects,
together with those of the computational domain and Sponge
parameters, are discussed in the corresponding sections.

\section{Boundary Reflections in Finite Computational Domains}
\label{sec:boundary}

\subsection{Numerical setup and observer waveform}
\label{sec:boundary-setup}

We first study boundary reflections in a finite computational domain without Sponge damping. Artificial boundary reflections are a common issue in numerical wave propagation
~\cite{ClaytonEngquist1977,Reynolds1978,Cerjan1985,KosloffKosloff1986,Sochacki1987,LiuSen2010,LiuSen2012}. Related boundary treatments have also been developed for
Schwarzschild and gravitational-wave calculations~\cite{Lau2004JCP,NovakBonazzola2004,AllenEtAl2004}.
Here, we investigate  how the position of the left boundary affects the waveform at a fixed observer location. In particular, we investigate whether moving the boundary toward the black-hole interior delays the returning reflected signal.

We consider axial gravitational perturbations of a Schwarzschild black hole with $M=1$ and $\ell=2$. The initial data are given by the Gaussian-modulated profile defined in Sec.~II. All initial-data parameters are kept fixed while the left boundary is varied.
The observer is located at $r_{\mathrm{obs}}^*=100M$.
The right boundary and final evolution time are both set to
$1500M$. Four left boundary locations are considered:
\[
r_{\min}^*=-50M,\,-75M,\,-100M,\,-125M.
\]
All calculations use the  Regge--Wheeler potential
in Eq.~\eqref{eq:rwpotential} and have no Sponge damping,
$\gamma(r_*)=0$.
The physical and computational parameters are listed in
Table~\ref{tab:boundary_setup}.

\begin{figure}[tb]
	\centering
	\includegraphics[width=\columnwidth]
	{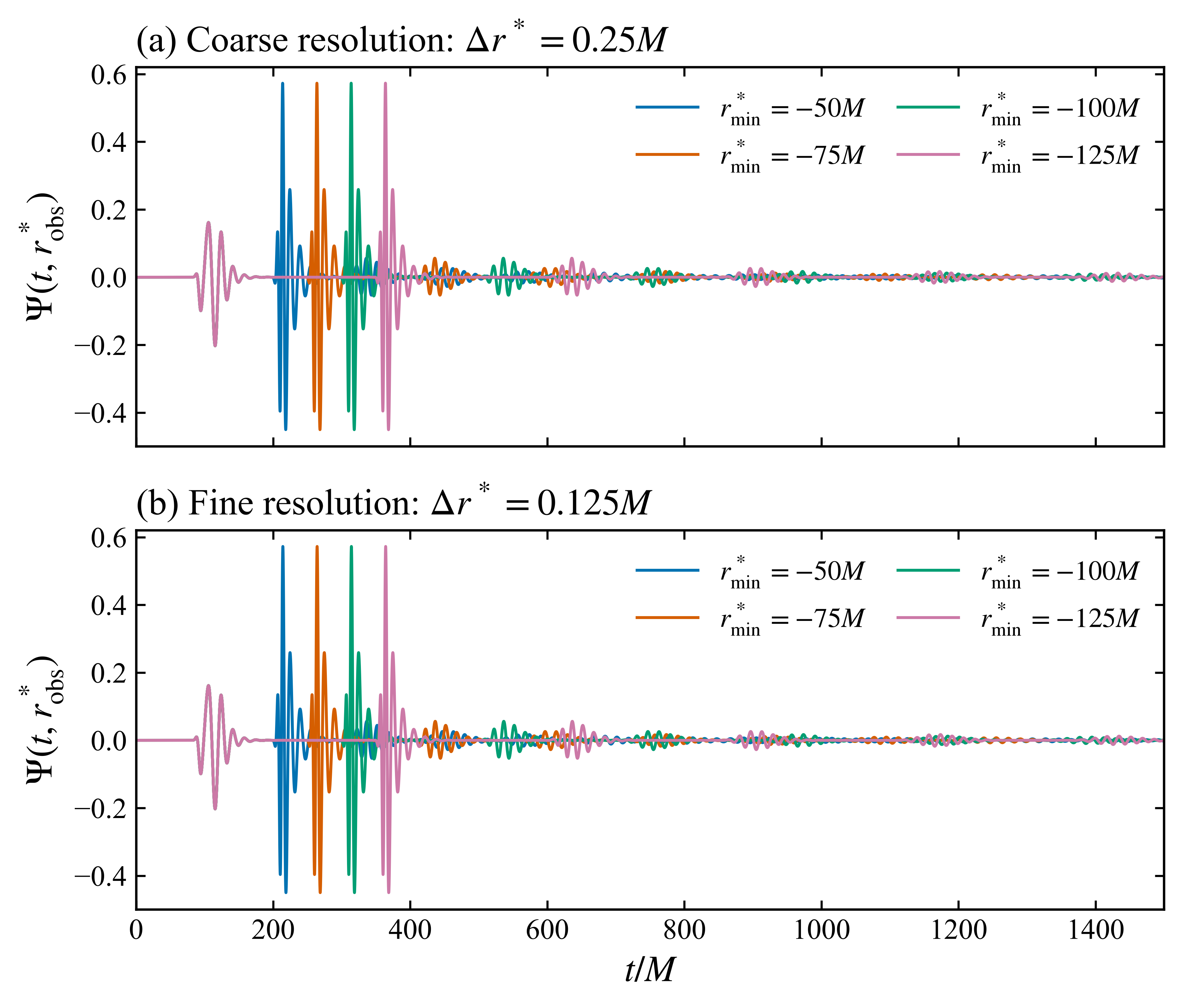}
	\caption{Observer waveforms $\Psi(t,r_{\mathrm{obs}}^*)$
		for four locations of the left computational boundary.
		The coarse- and fine-resolution results are shown separately.
		All evolutions are performed without Sponge damping.}
	\label{fig:boundary_waveforms}
\end{figure}

\begin{table}[tb]
	\caption{Physical and computational parameters for the
		finite-domain boundary-reflection experiments.}
	\label{tab:boundary_setup}
	\begin{ruledtabular}
		\begin{tabular}{ll}
			Parameter & Value\\
			\hline
			Black-hole mass & $M=1$\\
			Multipole number & $\ell=2$\\
			Initial-packet center & $r_0^*=10M$\\
			Initial-packet width & $\sigma=3M$\\
			Initial-packet modulation & $\nu=0.5/M$\\
			Observer location & $r_{\mathrm{obs}}^*=100M$\\
			Left boundary & $-50M,-75M,-100M,-125M$\\
			Right boundary & $r_{\max}^*=1500M$\\
			Final evolution time & $t_{\max}=1500M$\\
			Sponge damping & $\gamma(r_*)=0$
		\end{tabular}
	\end{ruledtabular}
\end{table}
We use fourth-order finite differences for the spatial
derivatives and the classical fourth-order Runge-Kutta
method for time integration. The observer waveform is
extracted using four-point Lagrange interpolation.
Two resolutions are considered, as listed in
Table~\ref{tab:boundary_resolutions}.
\begin{table}[tb]
	\caption{Numerical resolutions used in the finite-domain
		boundary-reflection experiments.}
	\label{tab:boundary_resolutions}
	\begin{ruledtabular}
		\begin{tabular}{lccc}
			Case & $\Delta r_*$ & $\Delta t$ & CFL\\
			\hline
			Coarse & $0.25M$ & $0.025M$ & $0.1$\\
			Fine   & $0.125M$ & $0.0125M$ & $0.1$
		\end{tabular}
	\end{ruledtabular}
\end{table}
Figure~\ref{fig:boundary_waveforms} shows the observer
waveforms for the four left boundary locations at both
resolutions. Before a reflected signal returns to the
observer, the waveforms from different boundary locations
are expected to give the same physical evolution, up to numerical roundoff and discretization effects. Once the reflected signals return, the waveforms begin to diverge.

\subsection{Boundary-dependent waveform differences and return time}
\label{sec:boundary-differences}

We compare the observer waveforms obtained with different left boundary locations. For two boundary positions, $r_{\min,1}^*$ and $r_{\min,2}^*$, we define their pairwise difference as
\begin{equation}
	D_{12}(t)=
	\Psi_{r_{\min,1}^*}(t,r_{\mathrm{obs}}^*)
	-
	\Psi_{r_{\min,2}^*}(t,r_{\mathrm{obs}}^*).
	\label{eq:boundary_waveform_difference}
\end{equation}

\begin{figure}[tb]
	\centering
	\includegraphics[width=\columnwidth]
	{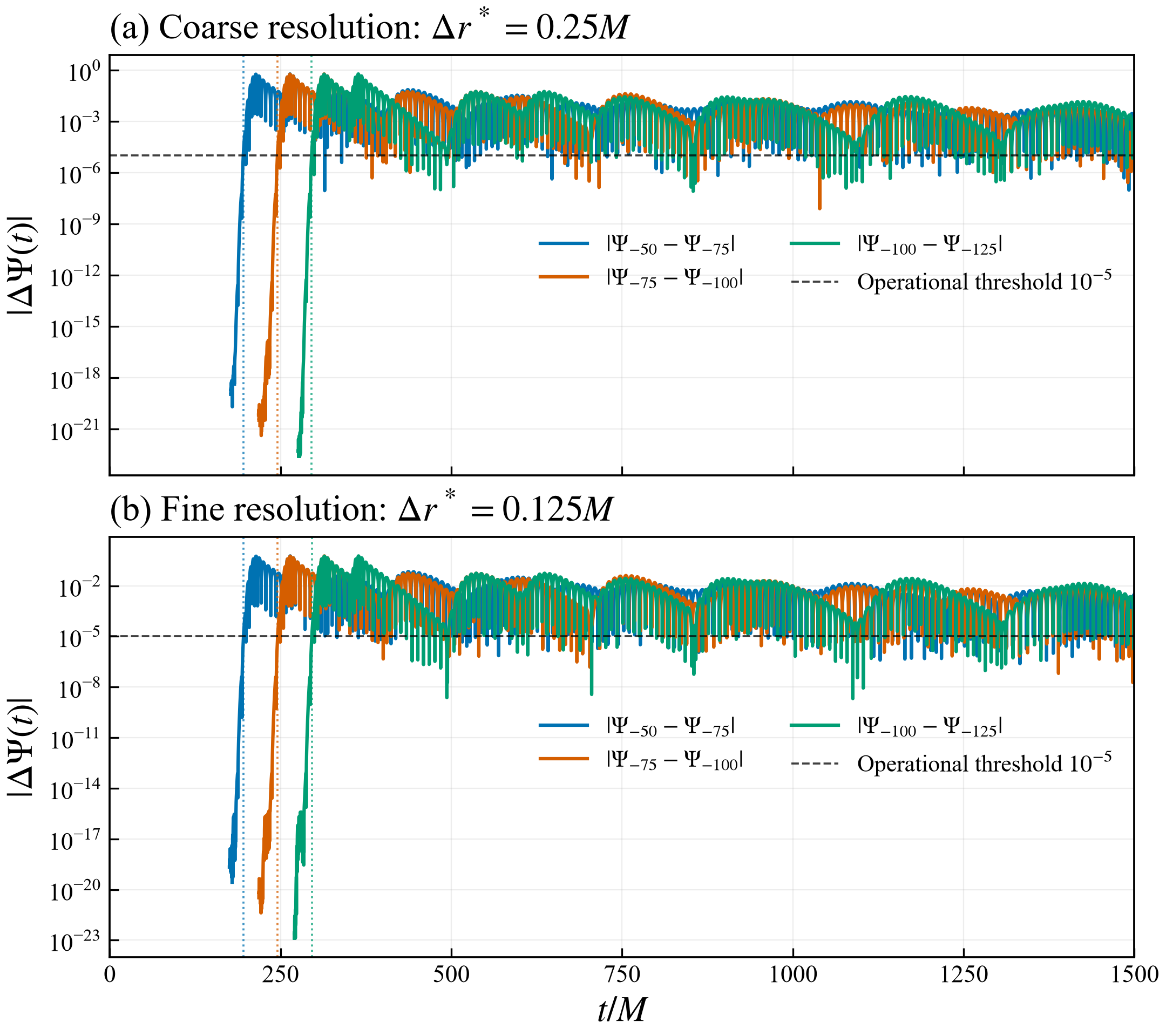}
	\caption{Absolute pairwise differences between observer
		waveforms obtained with adjacent left boundary locations.
		The differences are shown for the coarse and fine resolutions.}
	\label{fig:boundary_differences}
\end{figure}

We consider the three adjacent boundary pairs
$(-50M,-75M)$, $(-75M,-100M)$, and $(-100M,-125M)$.
Their absolute waveform differences are shown in
Fig.~\ref{fig:boundary_differences}.

The initial Gaussian profile is not compactly supported.
Consequently, the waveform differences are not expected
to remain exactly zero before the reflected signals return.
We therefore define an onset time using an absolute threshold:
it is the first time at which $|D_{12}(t)|$ exceeds the
threshold and remains above it for at least $0.5M$.
We use three thresholds, $10^{-6}$, $10^{-5}$, and $10^{-4}$.
For the threshold $10^{-5}$, the measured onset times are
listed in Table~\ref{tab:boundary_onsets}.

\begin{table}[tb]
	\caption{Threshold onset times of pairwise waveform
		differences for the threshold $|D_{12}|=10^{-5}$.}
	\label{tab:boundary_onsets}
	\begin{ruledtabular}
		\begin{tabular}{lcc}
			Boundary pair & Coarse ($M$) & Fine ($M$)\\
			\hline
			$(-50M,-75M)$   & 195.450 & 195.775\\
			$(-75M,-100M)$  & 245.450 & 245.775\\
			$(-100M,-125M)$ & 295.450 & 295.775
		\end{tabular}
	\end{ruledtabular}
\end{table}

When both boundaries are moved toward the black-hole interior
by $25M$, the onset time is delayed by approximately $50M$.
This agrees with the increase in the round-trip propagation
distance.

The onset time depends on the chosen threshold and is therefore
not the exact arrival time of a reflected signal. This
dependence is illustrated in Table~\ref{tab:threshold_sensitivity}
for the boundary pair $(-100M,-125M)$.

\begin{table}[t]
	\caption{Threshold dependence of the measured onset time
		for the $(-100M,-125M)$ boundary pair.}
	\label{tab:threshold_sensitivity}
	\begin{ruledtabular}
		\begin{tabular}{lcc}
			Threshold & Coarse ($M$) & Fine ($M$)\\
			\hline
			$10^{-6}$ & 294.400 & 294.675\\
			$10^{-5}$ & 295.450 & 295.775\\
			$10^{-4}$ & 297.050 & 297.3875
		\end{tabular}
	\end{ruledtabular}
\end{table}

A higher threshold gives a later onset time. The threshold
onset is thus used to compare waveform differences between
boundary configurations, rather than to specify the exact
arrival time of a reflected wave.

We also calculate the root-mean-square (RMS) and maximum
absolute differences before the boundary effect becomes
visible. For the $(-100M,-125M)$ pair, the results in the
interval $270M\leq t\leq285M$ are given in
Table~\ref{tab:boundary_baseline}.

\begin{table}[t]
	\caption{Baseline difference between the $(-100M,-125M)$
		waveforms in the interval $270M\leq t\leq285M$.}
	\label{tab:boundary_baseline}
	\begin{ruledtabular}
		\begin{tabular}{lcc}
			Resolution & RMS & Maximum $|D_{12}|$\\
			\hline
			Coarse &
			$2.04064204\times10^{-16}$ &
			$1.98170234\times10^{-15}$\\
			Fine &
			$2.25939973\times10^{-16}$ &
			$1.53789999\times10^{-15}$
		\end{tabular}
	\end{ruledtabular}
\end{table}

These values are at the level of double-precision floating-point
roundoff for the present calculation. They should be described
as baseline numerical differences, not as physical noise or a
measurable reflected signal.

We estimate the return time of a reflected signal from its
propagation path. The principal part of the Regge--Wheeler
equation in tortoise coordinates is
\begin{equation}
	\frac{\partial^2\Psi}{\partial t^2}
	-
	\frac{\partial^2\Psi}{\partial r_*^2}=0,
\end{equation}
which gives the characteristic speeds
\begin{equation}
	\frac{\dd r_*}{\dd t}=\pm1.
\end{equation}

A signal travels from the initial-packet center $r_0^*=10M$
to the left boundary $r_{\min}^*$ and then returns to the
observer at $r_{\mathrm{obs}}^*=100M$. The corresponding
round-trip travel-time estimate is
\begin{equation}
	t_{\mathrm{ref}}^{\mathrm{geom}}
	=
	(r_0^*-r_{\min}^*)
	+
	(r_{\mathrm{obs}}^*-r_{\min}^*)
	=
	110M-2r_{\min}^*.
	\label{eq:geometric_reflection_time}
\end{equation}

The estimated return times and measured peak times are listed
in Table~\ref{tab:reflection_peak_times}.

\begin{table}[t]
	\caption{Geometrical round-trip estimates and measured peak
		times of the returning boundary-reflection features.}
	\label{tab:reflection_peak_times}
	\begin{ruledtabular}
		\begin{tabular}{lccc}
			$r_{\min}^*$ &
			$t_{\mathrm{ref}}^{\mathrm{geom}}$ &
			Coarse peak &
			Fine peak\\
			\hline
			$-50M$  & 210 & 213.800 & 214.125\\
			$-75M$  & 260 & 263.800 & 264.125\\
			$-100M$ & 310 & 313.800 & 314.125\\
			$-125M$ & 360 & 363.800 & 364.125
		\end{tabular}
	\end{ruledtabular}
\end{table}

\begin{figure}[t]
	\centering
	\includegraphics[width=\columnwidth]
	{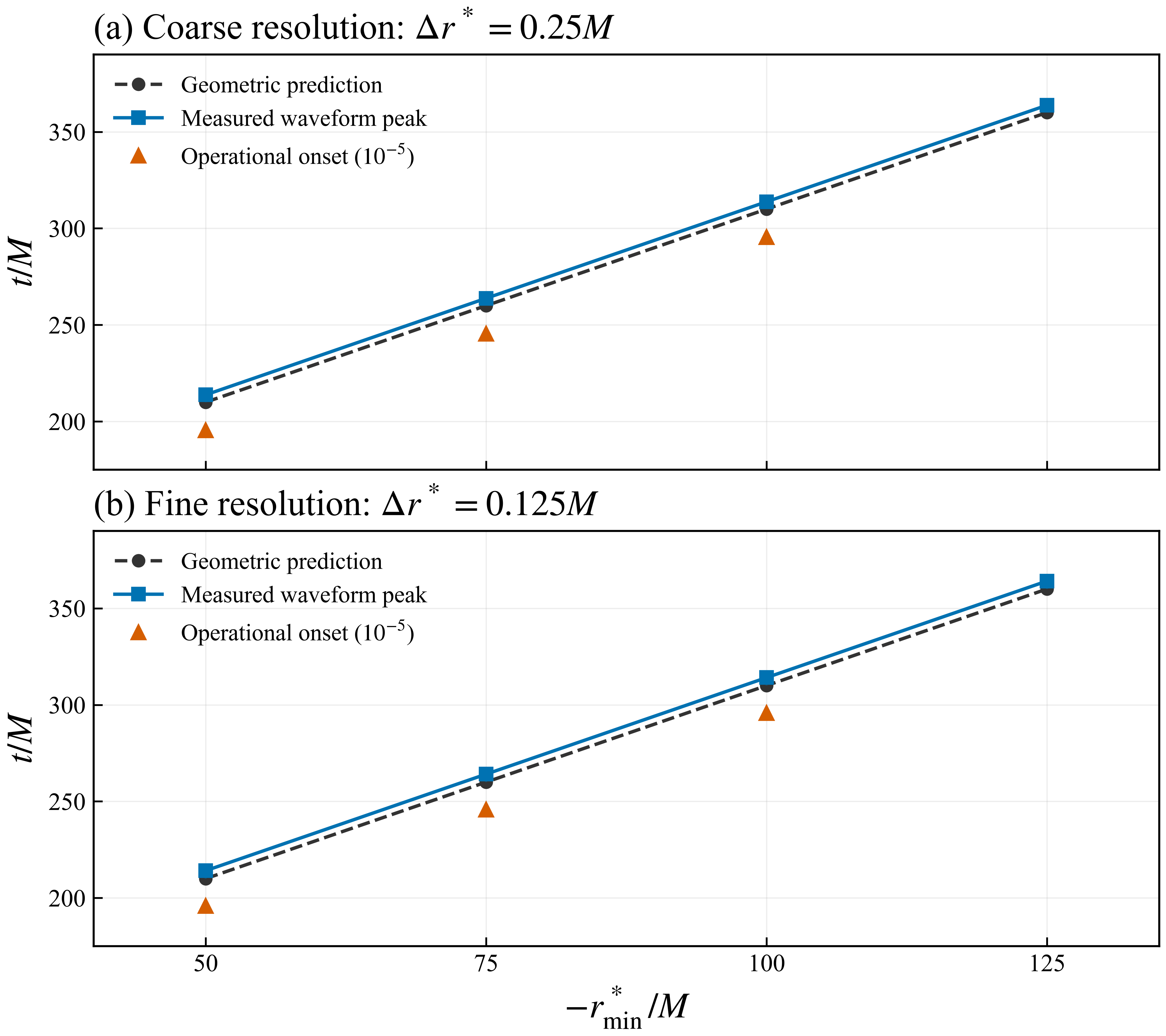}
	\caption{Comparison of geometrical round-trip return-time
		estimates with the peak times measured from the numerical
		observer waveforms for the four left boundary locations.
		Results are shown for both spatial resolutions.}
	\label{fig:reflection_times}
\end{figure}

The peak times are obtained from the maximum absolute
waveform difference within a prescribed window around
$t_{\mathrm{ref}}^{\mathrm{geom}}$. As shown in
Fig.~\ref{fig:reflection_times}, the measured peaks occur
slightly later than the geometrical estimates. The delays
are $3.800M$ on the coarse grid and $4.125M$ on the fine
grid. Moving the left boundary toward the black-hole interior
by $25M$ delays both the estimated return time and the
measured peak by approximately $50M$. The same shift is
observed at both resolutions. The figure also shows the
threshold onset times defined above.

The boundary-dependent shift in the measured peak times
agrees with the geometrical prediction. This supports the
interpretation that the late-time waveform differences are
caused by reflections from the artificial left boundary.
The small offset between the measured peaks and the
geometrical estimates is consistent with the effect of
scattering by the Regge--Wheeler potential, which can change
the waveform and shift its peak.

\subsection{Cross-resolution consistency}
\label{sec:cross-resolution-boundary}

We compare the boundary-reflection waveforms obtained at two
spatial resolutions,
$(\Delta r_*,\Delta t)=(0.25M,0.025M)$ and
$(0.125M,0.0125M)$, with the same CFL number.
The comparison is performed for three left boundary locations:
$r_{\min}^*=-50M$, $-75M$, and $-100M$.

For each boundary location, the reflection time is estimated
from the propagation distance between the initial Gaussian
center, the left boundary, and the observer:
\begin{equation}
	t_{\rm ref}
	=(r_0^*-r_{\min}^*)+(r_{\rm obs}^*-r_{\min}^*)
	=110M-2r_{\min}^*,
\end{equation}
where $r_0^*=10M$ is the initial Gaussian center and
$r_{\rm obs}^*=100M$ is the observation position.
The comparison is restricted to the interval
\begin{equation}
	t_{\rm ref}-15M \leq t \leq t_{\rm ref}+15M.
\end{equation}
The resulting intervals are $[195M,225M]$,
$[245M,275M]$, and $[295M,325M]$, respectively.

Since the two resolutions have different time steps, both
waveforms are linearly interpolated onto a common time grid
with spacing $\Delta t_g=0.0125M$. Let
$\Psi_i^{\rm coarse}$ and $\Psi_i^{\rm fine}$ denote the
corresponding waveform values at the $i$-th grid point.
The relative $L_2$ difference  is
defined as
\begin{equation}
	\delta_{L_2}=
	\frac{
		\left[
		\frac{1}{N}\sum_{i=1}^{N}
		\left(
		\Psi_i^{\rm fine}-\Psi_i^{\rm coarse}
		\right)^2
		\right]^{1/2}
	}{
		\left[
		\frac{1}{N}\sum_{i=1}^{N}
		\left(\Psi_i^{\rm coarse}\right)^2
		\right]^{1/2}
	},
	\label{eq:cross_resolution_l2_raw}
\end{equation}
where $N$ is the number of points on the common time grid.

\begin{figure}[t]
	\centering
	\includegraphics[width=\columnwidth]
	{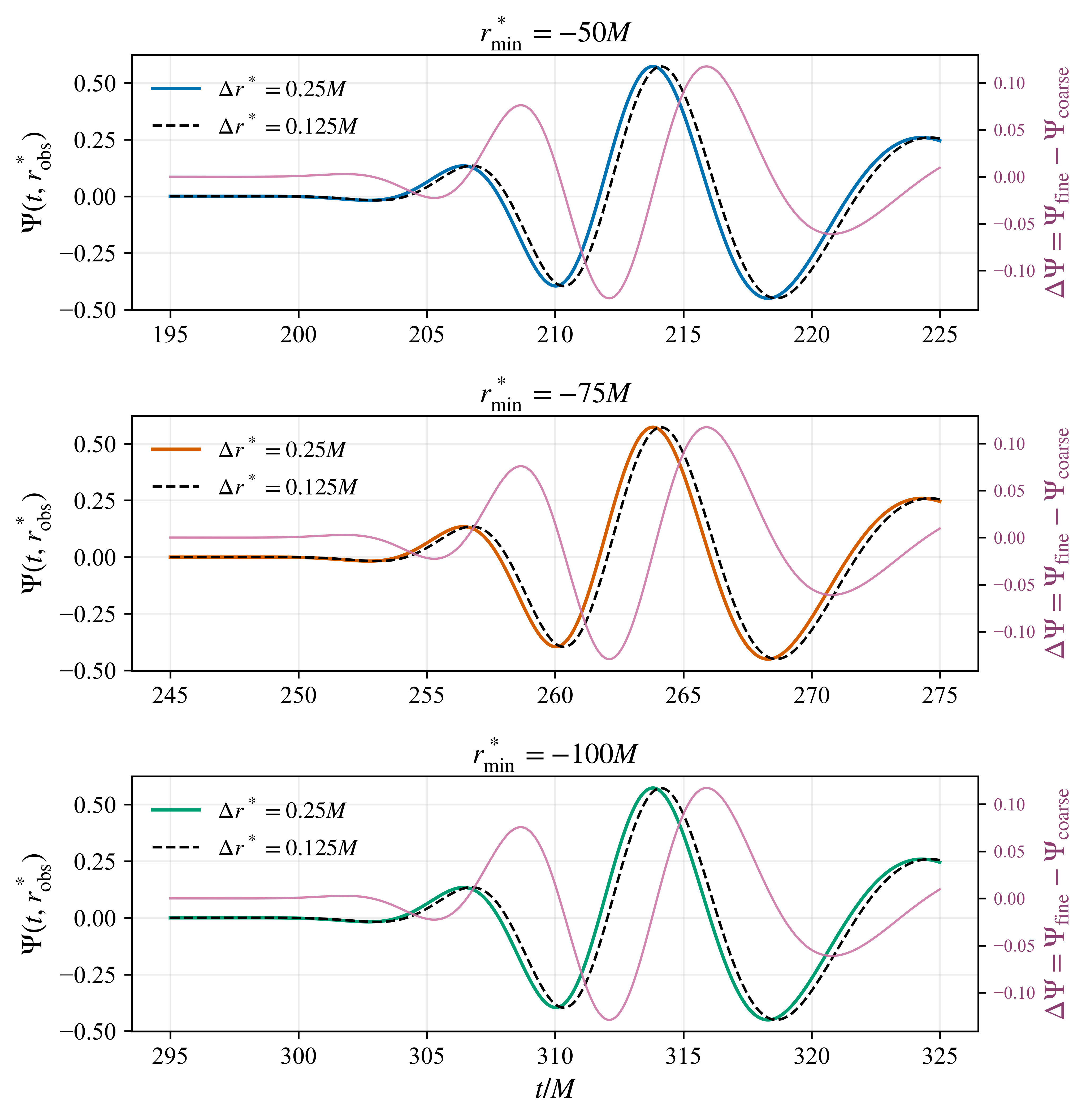}
	\caption{Comparison of the coarse- and fine-grid
		waveforms and their pointwise differences before
		temporal alignment for three left boundary locations.
		The pink curves show the differences between the
		two waveforms.}
	\label{fig:cross_resolution}
\end{figure}

Figure~\ref{fig:cross_resolution} compares the coarse- and
fine-grid waveforms and their pointwise differences,
$\Delta\Psi_i=\Psi_i^{\rm fine}-\Psi_i^{\rm coarse}$.
The pink curves show these differences before temporal
alignment. The corresponding relative $L_2$ differences
are $0.220629$, $0.220329$, and $0.220031$ for the three
boundary locations, respectively.

To determine the time shift between the two waveforms,
we calculate their normalized cross-correlation.
After subtracting their respective mean values, the two
waveform sequences are written as
\begin{equation}
	a_i=\Psi_i^{\rm coarse}-\bar{\Psi}^{\rm coarse},
	\qquad
	b_i=\Psi_i^{\rm fine}-\bar{\Psi}^{\rm fine},
\end{equation}
where $\bar{\Psi}^{\rm coarse}$ and
$\bar{\Psi}^{\rm fine}$ are the mean values over the
comparison interval. For an integer shift $k$, the
normalized cross-correlation is
\begin{equation}
	C(k)=
	\frac{\displaystyle\sum_{i\in I_k}a_i b_{i+k}}
	{\displaystyle
		\left[
		\sum_{i\in I_k}a_i^2
		\sum_{i\in I_k}b_{i+k}^2
		\right]^{1/2}},
	\label{eq:cross_resolution_crosscorr}
\end{equation}
where
\begin{equation}
	I_k=\left\{i\in\mathbb{Z}\,\middle|\,
	1\leq i\leq N,\quad 1\leq i+k\leq N
	\right\}.
\end{equation}
The time shift corresponding to the maximum cross-correlation
is determined by
\begin{equation}
	\Delta t_{\rm cc}=k_{\rm max}\Delta t_g,	\qquad
		k_{\rm max}=
	\underset{|k\Delta t_g|\leq 2M}
	{\arg\max}\,C(k).
	\label{eq:cross_resolution_time_shift}
\end{equation}
For all three boundary locations, the maximum occurs at
$k_{\rm max}=25$. With $\Delta t_g=0.0125M$, the
corresponding time shift is
\begin{equation}
	\Delta t_{\rm cc}
	=0.3125M.
\end{equation}
Thus, the fine-grid waveform is delayed by $0.3125M$
relative to the coarse-grid waveform.

We then account for this time shift and calculate the
relative $L_2$ difference again. The fine-grid waveform
is compared with the coarse-grid waveform according to
\begin{equation}
	\Psi_{\rm fine}(t_i+\Delta t_{\rm cc})
	\quad \text{and} \quad
	\Psi_{\rm coarse}(t_i).
\end{equation}
The relative $L_2$ difference after temporal alignment is
\begin{equation}
	\delta_{L_2}^{\rm align}=
	\frac{
		\left[
		\frac{1}{N'}\sum_{i=1}^{N'}
		\left(
		\Psi_{\rm fine}(t_i+\Delta t_{\rm cc})
		-\Psi_{\rm coarse}(t_i)
		\right)^2
		\right]^{1/2}
	}{
		\left[
		\frac{1}{N'}\sum_{i=1}^{N'}
		\left(\Psi_{\rm coarse}(t_i)\right)^2
		\right]^{1/2}
	},
	\label{eq:cross_resolution_l2_aligned}
\end{equation}
where $N'$ is the number of common time points remaining
after the shift. The resulting relative $L_2$ differences
are $0.004766$, $0.004573$, and $0.004415$, respectively.

The relative $L_2$ differences decrease from approximately
$0.22$ before alignment to $0.0044$--$0.0048$ after
alignment. This indicates that most of the difference
in the direct waveform comparison is associated with
the time shift between the two resolutions. After
accounting for this shift, the remaining waveform
differences are small.

These results show that boundary-reflection signals
are observed at both grid resolutions. The two
resolutions produce closely matching waveforms after
temporal alignment, although their original time
positions differ by $0.3125M$.

\section{Reflection Suppression by Sponge Layers}
\label{sec:suppression}

\subsection{Perturbation Propagation in the Sponge Region}

We first investigate the attenuation of a perturbation as it propagates toward the artificial left boundary through the Sponge layer. We use the continuous damping-term formulation commonly adopted in time-domain wave calculations ~\cite{Sochacki1987,CompaniTabrizi1986}. This experiment tests the local action of the damping term.  We evolve the axial gravitational perturbation of a Schwarzschild black hole with $M=1$ and $\ell=2$, using the Regge--Wheeler equation with the position-dependent damping term introduced in Sec.~II. The Gaussian-modulated wave packet parameters are
\begin{equation}
	A=1,\qquad
	r_0^*=-50M,\qquad
	\sigma=5M,\qquad
	\nu=0.373M^{-1}.
	\label{eq:ch4_initial_parameters}
\end{equation}
The initial time derivative is chosen as
\begin{equation}
	\Pi(0,r_*) =
	\left.\frac{\partial\Psi}{\partial r_*}\right|_{t=0},
	\label{eq:ch4_initial_pi}
\end{equation}
which launches the wave packet  toward decreasing $r_*$.
The Sponge layer is placed to the left of the physical region. Its
transition region is
\begin{equation}
	-150M \leq r_* \leq -100M,
\end{equation}
with
\begin{equation}
	r_{\rm in}^*=-100M,\qquad
	w=50M,\qquad
	\gamma_0=0.10M^{-1}.
	\label{eq:ch4_sponge_parameters}
\end{equation}
The damping is zero to the right of the transition interval and
equals $\gamma_0$ in the fully damped region to its left. We use
$N=1401$ grid points, $\Delta r_*=0.25M$, $\Delta t=0.025M$, and
evolve to $T=160M$. The runs with and without Sponge damping use the
same initial data and grid.

\begin{figure}[t]
	\centering
	\includegraphics[width=\columnwidth]
	{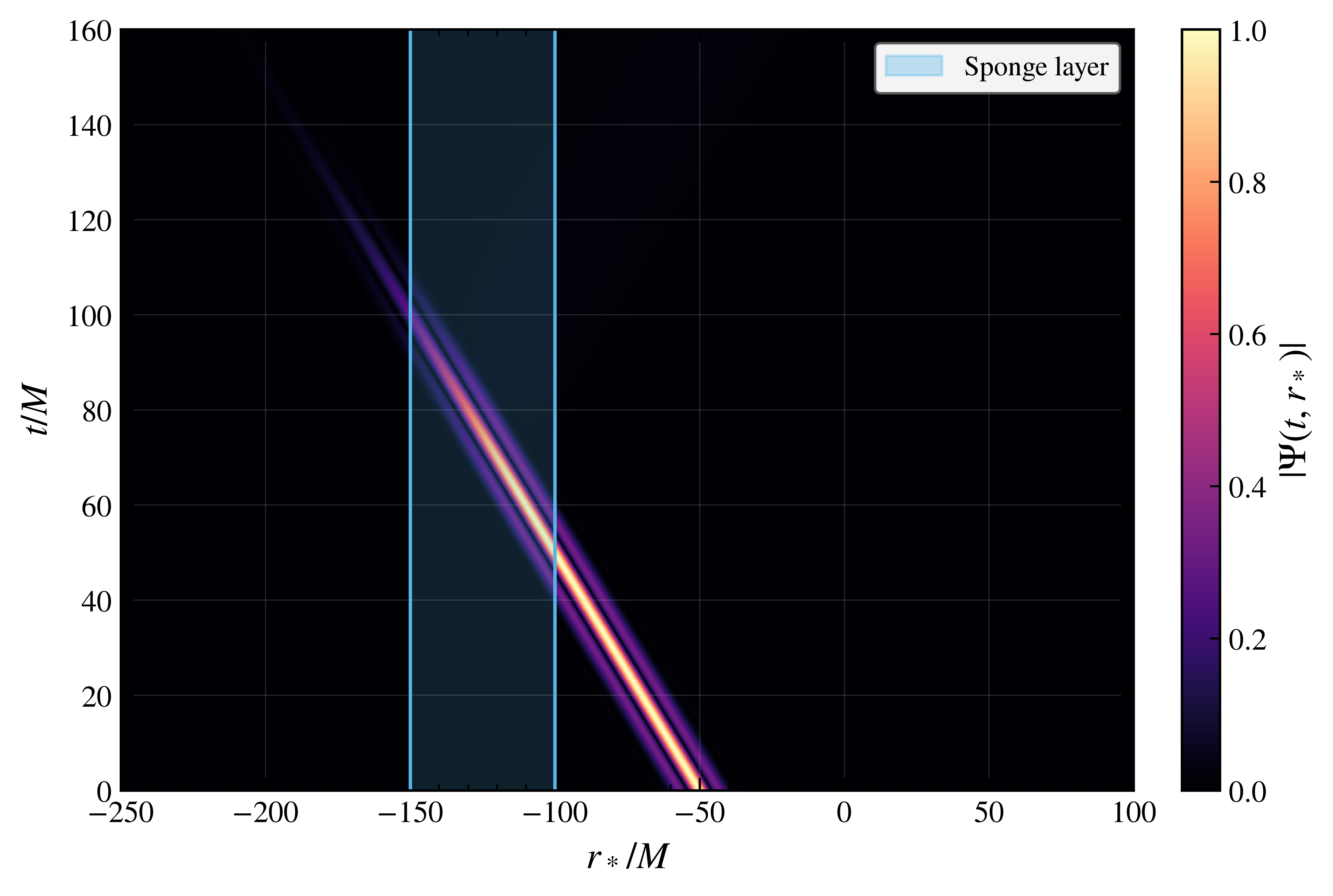}
	\caption{Space-time distribution of the absolute perturbation
		amplitude $|\Psi(t,r_*)|$ for the evolution with Sponge damping.
		The packet propagates toward decreasing $r_*$ and is attenuated
		as it enters and traverses the Sponge layer. The transition
		interval is $-150M\leq r_*\leq-100M$.}
	\label{fig:ch4_sponge_spacetime}
\end{figure}
\begin{figure}[t]
	\centering
	\includegraphics[width=\columnwidth]
	{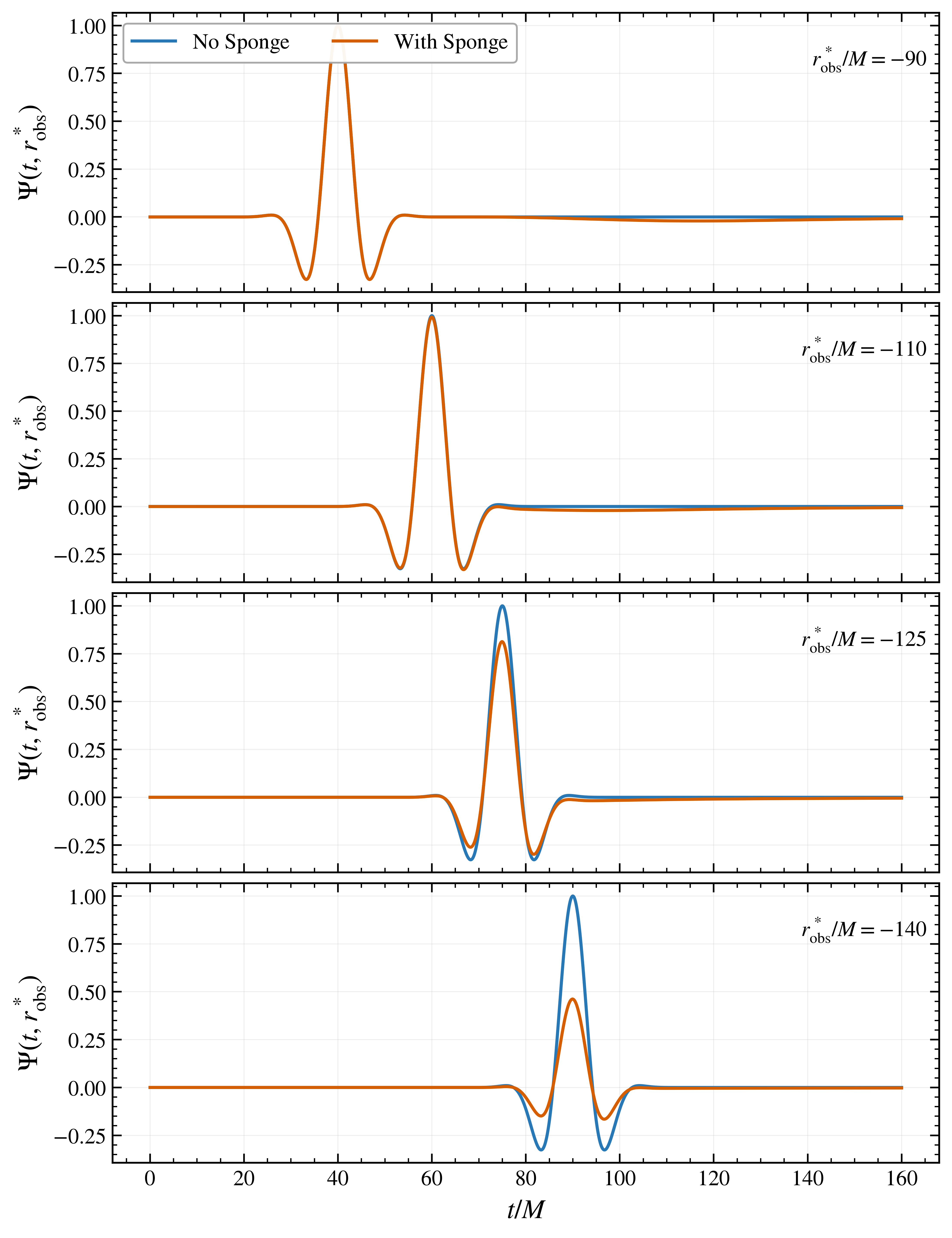}
	\caption{Signed observer waveforms $\Psi(t,r_{\mathrm{obs}}^*)$ at
		four fixed probe locations. The results with and without Sponge
		damping are compared at each location. The exterior probe at
		$r_{\mathrm{obs}}^*=-90M$ shows close agreement, whereas the
		amplitudes at probes inside the Sponge decrease with increasing
		penetration depth.}
	\label{fig:ch4_probe_waveforms}
\end{figure}

Figure~\ref{fig:ch4_sponge_spacetime} shows $|\Psi(t,r_*)|$ during
the damped evolution. The packet propagates toward decreasing $r_*$,
enters the transition interval, and is attenuated as it moves farther
into the Sponge. The probe waveforms in Figure~\ref{fig:ch4_probe_waveforms}
show the same behavior. At the exterior probe, $r_{\mathrm{obs}}^*=-90M$,
the damped and undamped waveforms are nearly identical over the
evolution shown. Inside the Sponge, the amplitude decreases with
increasing penetration depth.
For comparison, we calculate the maximum absolute
amplitude at each probe location,
\begin{equation}
	\Psi_{\rm peak}(r_{\mathrm{obs}}^*) =
	\max_{0\leq t\leq T}
	\left|\Psi(t,r_{\mathrm{obs}}^*)\right|.
	\label{eq:ch4_probe_peak}
\end{equation}
Table~\ref{tab:ch4_probe_peak} lists the peak amplitudes. At
$r_{\mathrm{obs}}^*=-90M$, outside the transition interval, the two
values agree to the displayed precision. Within the Sponge, the
damped peak decreases from $0.9923$ at $r_{\mathrm{obs}}^*=-110M$
to $0.8129$ at $-125M$ and $0.4618$ at $-140M$, while the undamped
values remain close to unity. The attenuation is therefore localized
mainly within the prescribed Sponge region.

\begin{table}[t]
	\caption{Maximum absolute waveform amplitudes at the four probe
		locations for evolutions with and without Sponge damping. The
		quantity is defined by Eq.~\eqref{eq:ch4_probe_peak} over
		$0\leq t\leq160M$.}
	\label{tab:ch4_probe_peak}
	\begin{ruledtabular}
		\begin{tabular}{ccc}
			$r_{\mathrm{obs}}^*/M$ &
			No Sponge &
			With Sponge \\
			\hline
			$-90$  & $1.00000062$ & $1.00000062$ \\
			$-110$ & $1.00000062$ & $0.99229304$ \\
			$-125$ & $1.00000061$ & $0.81293365$ \\
			$-140$ & $1.00000061$ & $0.46181426$
		\end{tabular}
	\end{ruledtabular}
\end{table}

Multiplying the damped wave equation by $\partial_t\Psi$ gives the
usual wave-energy balance with a nonnegative volume-loss term
proportional to $\gamma(\partial_t\Psi)^2$
~\cite{LeVeque2007}. We define the instantaneous power removed by the
Sponge term as
\begin{equation}
	P_{\rm Sponge}(t) =
	\int_{r_{\min}^*}^{r_{\max}^*}
	\gamma(r_*)
	\left[\partial_t\Psi(t,r_*)\right]^2
	\,\mathrm{d}r_*,
	\label{eq:ch4_sponge_power}
\end{equation}
and the corresponding cumulative dissipation as
\begin{equation}
	E_{\rm diss}(t) =
	\int_0^t P_{\rm Sponge}(t')\,\mathrm{d}t'.
	\label{eq:ch4_cumulative_dissipation}
\end{equation}
We obtain the cumulative dissipation by integrating the instantaneous
power in time. It measures the energy removed by the damping term,
not the total field energy.
\begin{figure}[t]
	\centering
	\includegraphics[width=\columnwidth]
	{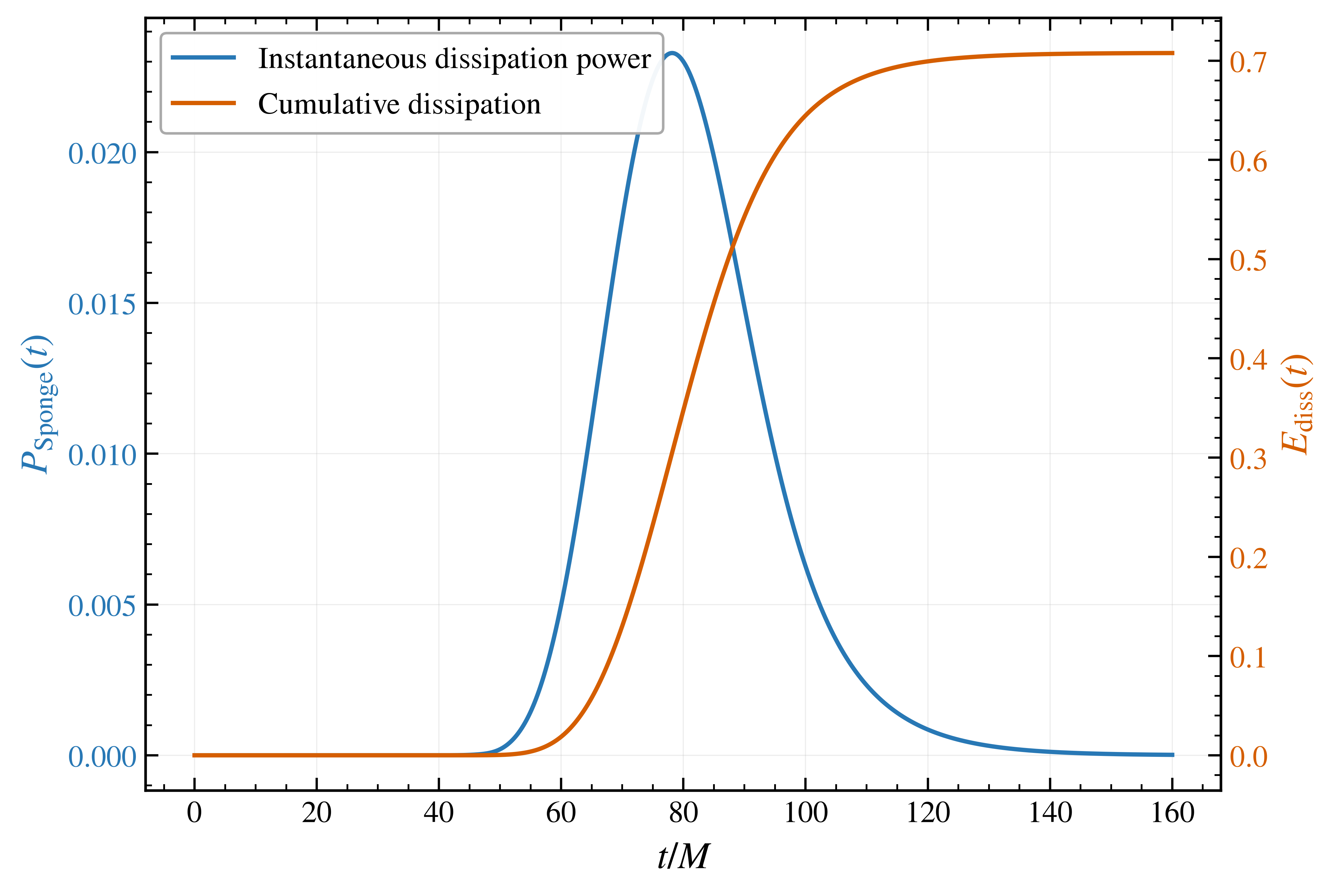}
	\caption{Instantaneous Sponge dissipation power
		$P_{\rm Sponge}(t)$ and cumulative dissipation
		$E_{\rm diss}(t)$, defined in Eqs.~\eqref{eq:ch4_sponge_power}
		and \eqref{eq:ch4_cumulative_dissipation}. The increase in
		cumulative dissipation records the energy removed by the
		damping term during propagation through the Sponge layer.}
	\label{fig:ch4_sponge_dissipation}
\end{figure}
As shown in Figure~\ref{fig:ch4_sponge_dissipation}, the instantaneous
dissipation power becomes appreciable when the packet traverses the
Sponge region. Its maximum is
\begin{equation}
	P_{\rm Sponge}^{\rm max}
	\simeq 2.3286\times10^{-2},
	\qquad
	t_{\rm max}\simeq78.15M.
	\label{eq:ch4_peak_dissipation}
\end{equation}
The cumulative dissipation increases as the wave packet propagates
through the damping layer, reaching
\begin{equation}
	E_{\rm diss}(160M)\simeq 0.707683.
	\label{eq:ch4_final_cumulative_dissipation}
\end{equation}
The power and its time integral show when and how much energy is
removed by the damping term as the packet crosses the Sponge region.
Together with the space-time distribution and probe waveforms, these
results show that the Sponge attenuates the packet within the prescribed
damping region. The close agreement at the exterior probe also indicates
that, for the parameters and time interval considered here, the damping
does not noticeably change the waveform at that location.

\subsection{Reflection Characteristics and Suppression}

\subsubsection{Incident and Reflected Wave Decomposition}
\label{sec:ch4_characteristic_decomposition}

Attenuation inside the Sponge does not by itself show how much the
layer reduces the signal returning from the artificial boundary. We
therefore decompose the perturbation at the observer into components
propagating toward and away from the left boundary. Let
\begin{equation}
  \Phi(t,r_*)=\frac{\partial\Psi(t,r_*)}{\partial r_*},
  \label{eq:ch4_phi_definition}
\end{equation}
together with $\Pi=\partial_t\Psi$, we define the two local
characteristic amplitudes by
\begin{align}
  A_{\rm in}(t,r_*)&=\frac{1}{2}\left(\Pi+\Phi\right),
  \label{eq:ch4_ain}\\
  A_{\rm ref}(t,r_*)&=\frac{1}{2}\left(\Phi-\Pi\right).
  \label{eq:ch4_aref}
\end{align}
For the principal wave operator in tortoise coordinates,
$A_{\rm in}$ propagates toward decreasing $r_*$ and $A_{\rm ref}$
toward increasing $r_*$. This is the characteristic decomposition
of the one-dimensional wave equation~\cite{LeVeque2007}.
At the observer, the two amplitudes therefore represent the incident and returning components, respectively.

We apply this decomposition to paired evolutions with and without
Sponge damping. We use the initial data and Sponge profile specified above, with
the computational domain extended to
$-250M\leq r_*\leq300M$. The waveform is extracted at
$r_{\mathrm{obs}}^*=-90M$ up to $t=450M$, using
$\Delta r_*=0.125M$ and $\Delta t=0.0125M$. This domain and evolution
time allow a signal reflected at the left boundary to return to the
observer within the simulated interval, while avoiding interference from the right boundary.

\begin{figure}[t]
  \centering
  \includegraphics[width=\columnwidth]
  {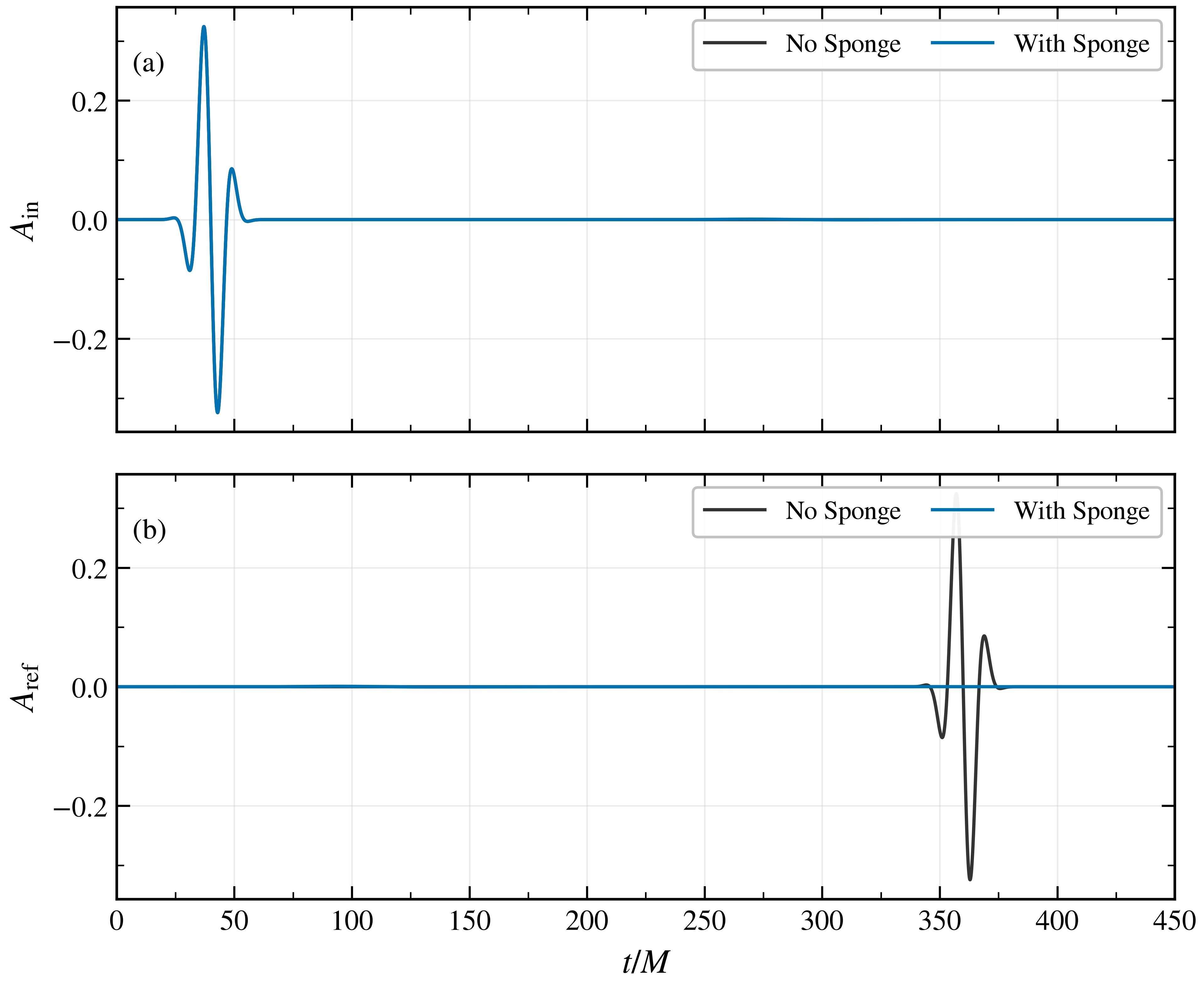}
  \caption{Local characteristic decomposition at
  $r_{\mathrm{obs}}^*=-90M$. The upper panel shows the incident amplitude
  $A_{\rm in}$, and the lower panel shows the reflected amplitude
  $A_{\rm ref}$, for evolutions without and with Sponge damping.
  The two incident signals are nearly identical, while the delayed
  reflected component is strongly suppressed in the Sponge evolution.}
  \label{fig:ch4_characteristic_decomposition}
\end{figure}

Figure~\ref{fig:ch4_characteristic_decomposition} shows the time evolution of the two characteristic amplitudes at the observation point. The incident components are nearly identical with and without Sponge damping, showing that the Sponge has little effect on the main wave propagating towards the left. In contrast, the reflected component exhibits a pronounced delayed signal in the undamped evolution, which is substantially reduced by the Sponge. This confirms that the Sponge layer does not eliminate the reflected wave at the observation point. Instead, it absorbs the perturbation propagating towards the artificial boundary before the wave reaches the boundary, thereby reducing the reflection that subsequently returns to the observation region.

\subsubsection{Energy Flux and Local Reflection}
\label{sec:ch4_flux_reflection_coefficient}

The characteristic amplitudes determine the local directional
energy flux. From the standard energy identity for the one-dimensional
wave equation~\cite{LeVeque2007}, we define the signed flux at the
observer as
\begin{equation}
  \mathcal{F}_{\rm obs}(t)
  =-\Pi(t,r_{\mathrm{obs}}^*)\Phi(t,r_{\mathrm{obs}}^*)
  =A_{\rm ref}^2(t,r_{\mathrm{obs}}^*)
   -A_{\rm in}^2(t,r_{\mathrm{obs}}^*).
  \label{eq:ch4_observer_flux}
\end{equation}
With this convention, negative flux corresponds to net transport
toward decreasing $r_*$, while positive flux corresponds to net
transport toward increasing $r_*$. Equation~\eqref{eq:ch4_observer_flux}
is the local energy flux at the extraction point. It is not the
global energy of the perturbation in the computational domain.

To measure the incident and returning components separately, we
integrate the squared characteristic amplitudes over selected time
windows,
\begin{align}
  E_{\rm in}
  &=\int_{\mathcal{W}_{\rm in}}
    A_{\rm in}^2(t,r_{\mathrm{obs}}^*)\,\mathrm{d}t.
  \label{eq:ch4_ein}
\end{align}
The incident window is chosen as
\(\mathcal{W}_{\rm in}=[0,100]M\). For the reflected component, we distinguish an early-time window
\(\mathcal{W}_{\rm early}=[50,200]M\) and a delayed-return window
\(\mathcal{W}_{\rm delayed}=[300,430]M\). The early and delayed returning signals may arise from different processes. The early signal may be related to the Sponge transition region or local wave effects, while the delayed signal is associated with reflection at the finite left boundary.

\begin{figure}[t]
  \centering
  \includegraphics[width=\columnwidth]
  {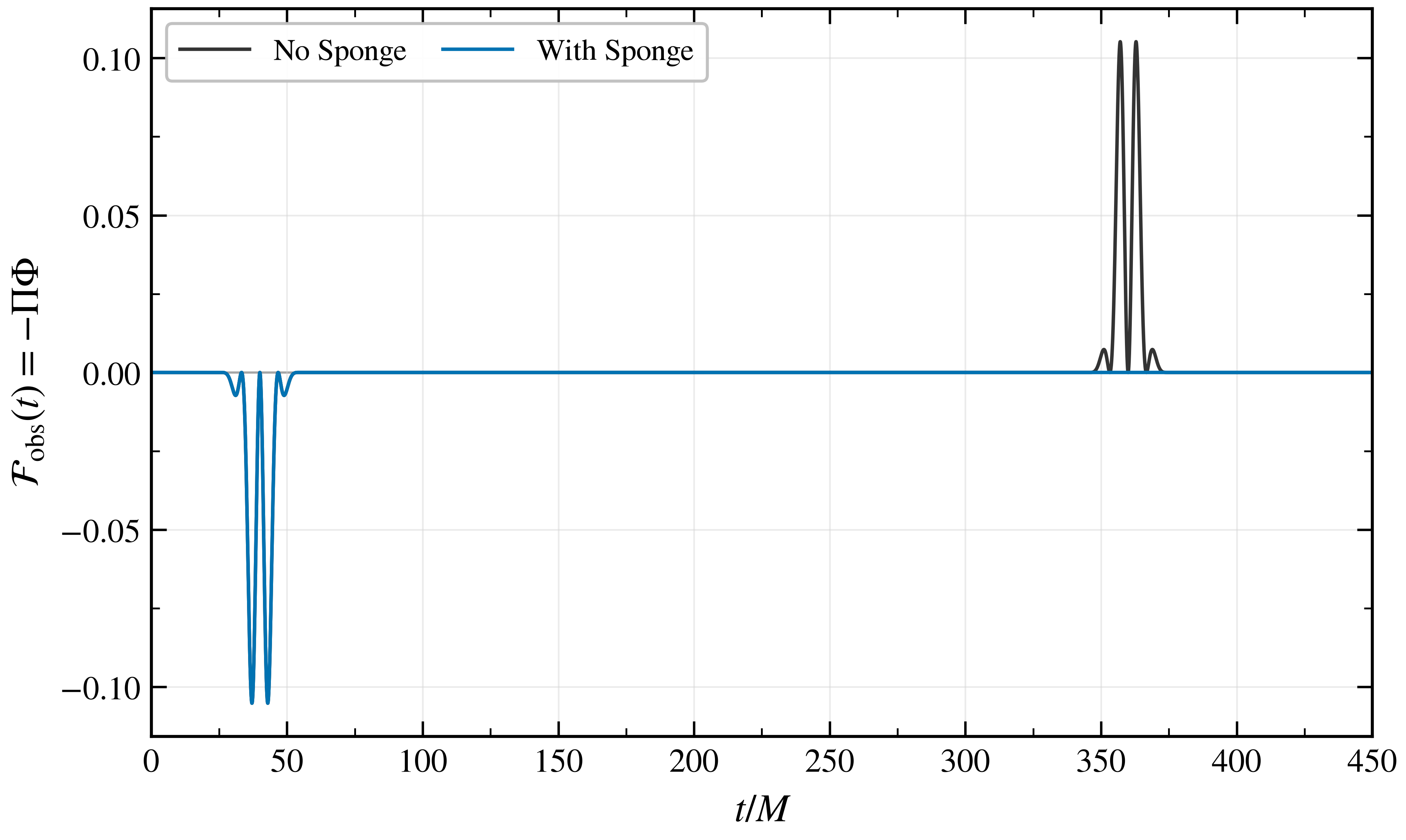}
  \caption{Signed local energy flux
  $\mathcal{F}_{\rm obs}=-\Pi\Phi$ at the observer
  $r_{\mathrm{obs}}^*=-90M$, for evolutions without and with Sponge
  damping. Negative and positive values indicate net transport
  toward decreasing and increasing $r_*$, respectively.}
  \label{fig:ch4_observer_energy_flux}
\end{figure}

The corresponding local characteristic-energy ratios are
\begin{align}
  \mathcal{R}_{\rm early}
  &=\frac{\displaystyle\int_{\mathcal{W}_{\rm early}}
       A_{\rm ref}^2\,\mathrm{d}t}
      {\displaystyle E_{\rm in}},
  \label{eq:ch4_rearly}\\
  \mathcal{R}_{\rm delayed}
  &=\frac{\displaystyle\int_{\mathcal{W}_{\rm delayed}}
       A_{\rm ref}^2\,\mathrm{d}t}
      {\displaystyle E_{\rm in}}.
  \label{eq:ch4_rdelayed}
\end{align}
These ratios compare the reflected and incident characteristic
content measured at the same observer. 
Figure~\ref{fig:ch4_observer_energy_flux} shows the signed flux
for both evolutions. The initial negative flux corresponds to the
incident wave travelling toward the left boundary. The later
positive contribution  corresponds to the
returning component and is strongly reduced by the Sponge.

\subsubsection{Delayed-Return Reflection Suppression}
\label{sec:ch4_delayed_reflection_suppression}

We now consider the delayed signal returning from the left boundary. Using the incident-energy definition given in the previous subsection, the fine-grid calculations yield
\begin{equation}
	E_{\rm in}^{(0)}=0.7078570415293,\qquad
	E_{\rm in}^{(S)}=0.7078570415295,
	\label{eq:ch4_incident_energy_values}
\end{equation}
where the superscripts $(0)$ and $(S)$ denote the calculations without and with Sponge damping, respectively. These values agree to the displayed precision, so the incident energies are effectively the same in the two calculations.

The delayed reflected-energy ratios are
\begin{equation}
	\mathcal{R}_{\rm delayed}^{(0)}
	=9.999999999661\times10^{-1},
	\label{eq:ch4_rdelayed_nosponge}
\end{equation}
for the calculation without Sponge damping, and
\begin{equation}
	\mathcal{R}_{\rm delayed}^{(S)}
	=1.419069060718\times10^{-6},
	\label{eq:ch4_rdelayed_sponge}
\end{equation}
for the calculation with Sponge damping. The suppression fraction is defined as
\begin{equation}
	\mathcal{S}
	=1-\frac{\mathcal{R}_{\rm delayed}^{(S)}}
	{\mathcal{R}_{\rm delayed}^{(0)}}.
	\label{eq:ch4_suppression_fraction}
\end{equation}
For the present configuration,
\begin{equation}
	\boxed{\mathcal{S}=0.9999985809309
		\simeq99.999858\%.}
	\label{eq:ch4_suppression_result}
\end{equation}
Thus, the delayed reflected-energy ratio with Sponge damping is about $1.42\times10^{-6}$ of its value without Sponge damping.	

\begin{figure}[t]
	\centering
	\includegraphics[width=\columnwidth]
	{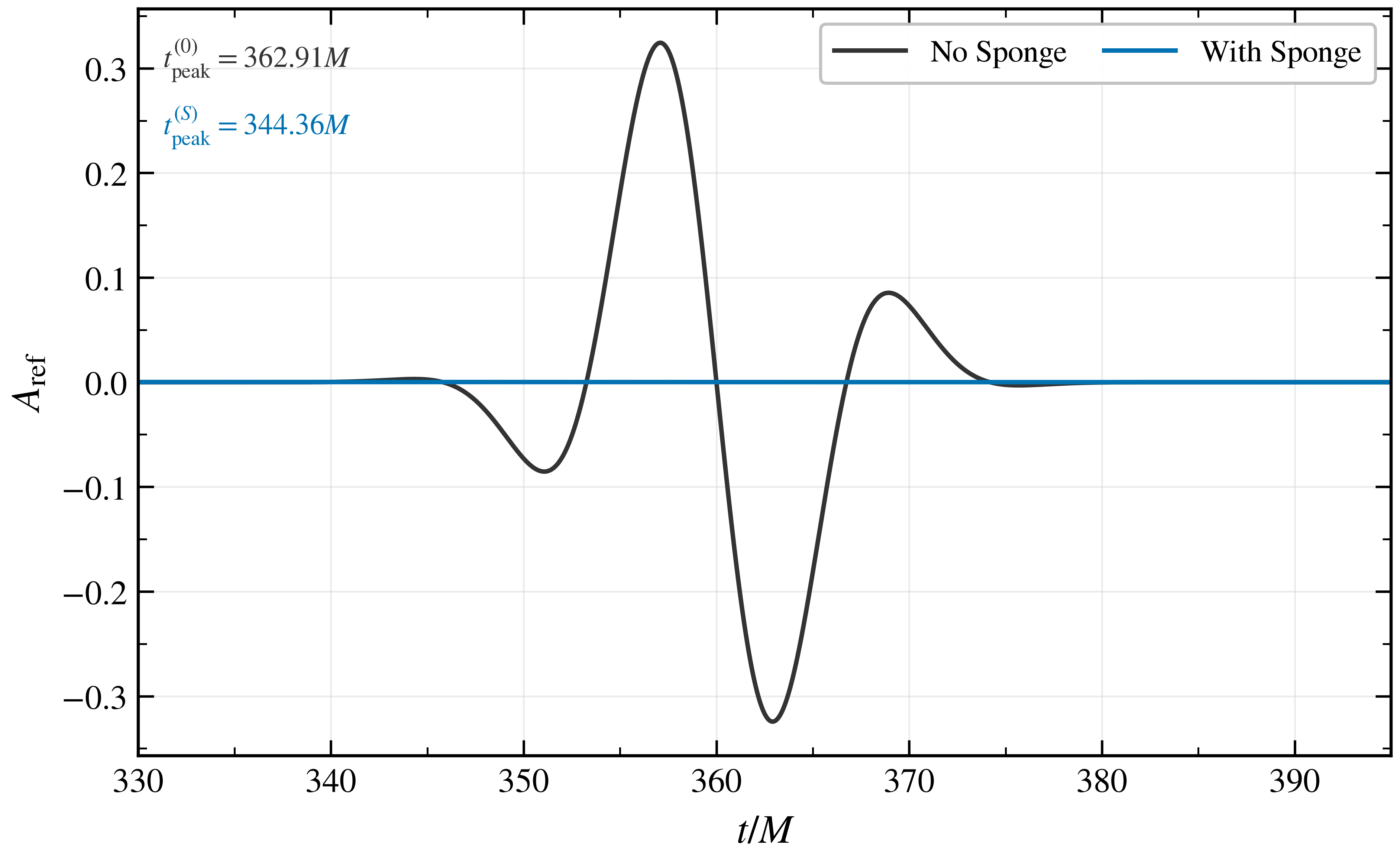}
	\caption{Delayed reflected characteristic amplitude at the
		observer over $330M\leq t\leq395M$. The same vertical
		scale is used for the calculations without and with Sponge
		damping. The delayed signal is prominent without Sponge
		damping and is strongly suppressed when the absorbing layer
		is included.}
	\label{fig:ch4_delayed_return}
\end{figure}

Figure~\ref{fig:ch4_delayed_return} compares the reflected characteristic amplitudes over $330M\leq t\leq395M$, using the same vertical scale for both calculations. A pronounced delayed signal is present without Sponge damping, whereas the amplitude is much smaller when Sponge damping is included. The marked point on the Sponge curve indicates the largest
remaining amplitude in the interval $330M\leq t\leq395M$.
It does not represent a distinct peak of the delayed signal
reflected from the left boundary.

The early-time reflected-energy ratios are
\begin{equation}
	\begin{aligned}
		\mathcal{R}_{\rm early}^{(0)}
		&=1.424091852813\times10^{-15},\\
		\mathcal{R}_{\rm early}^{(S)}
		&=2.266700051292\times10^{-5}.
	\end{aligned}
	\label{eq:ch4_early_reflection_values}
\end{equation}
Without Sponge damping, the early-time ratio
$\mathcal{R}_{\rm early}^{(0)}$ is at the numerical-noise level.
With Sponge damping, $\mathcal{R}_{\rm early}^{(S)}$ has a
small but nonzero value. However, this value alone does not
show whether the returning signal originates from the Sponge
transition region or from another local wave effect. We
therefore focus on the delayed window, which contains the
signal associated with reflection from the finite left
boundary.

To check the dependence of the results on grid resolution,
we compare the coarse-grid calculation,
$(\Delta r_*,\Delta t)=(0.25M,0.025M)$, with the fine-grid
calculation, $(\Delta r_*,\Delta t)=(0.125M,0.0125M)$.
The relative differences in $\mathcal{R}_{\rm delayed}$
and $\mathcal{S}$ are approximately $1.41\times10^{-6}$
and $2.00\times10^{-12}$, respectively. The relative
difference in $\mathcal{R}_{\rm delayed}^{(0)}$ is
approximately $1.05\times10^{-9}$. Thus, halving both
the spatial and temporal grid spacings produces negligible
changes in these quantities. This comparison shows that
the delayed-reflection suppression result is insensitive
to the grid refinement considered here. 

The characteristic amplitudes show that the delayed reflected
waveform is strongly reduced when Sponge damping is included.
The local flux and the reflected-energy ratios give the same
result. The degree of reflection suppression depends on the
Sponge parameters, as discussed in the following subsections.

\subsection{Effects of Sponge Parameters}
\subsubsection{Damping Strength}
\label{sec:ch4_damping_strength}

We first vary the maximum damping strength $\gamma_0$ while
keeping the Sponge geometry and the other numerical parameters fixed.
The transition-region width is examined separately in the next
subsection.
The Sponge transition interval is fixed at
$-150M\leq r_*\leq-100M$, corresponding to
$r_{\rm in}^*=-100M$ and $w=50M$. We vary only the maximum damping
strength over
\begin{equation}
  \gamma_0 M =
  0,\ 0.025,\ 0.050,\ 0.075,\ 0.100,\ 0.150,\ 0.200.
  \label{eq:ch4_gamma_scan}
\end{equation}
The case $\gamma_0=0$ provides the undamped reference. The computational domain is
$-250M\leq r_*\leq300M$, with
\begin{equation}
  \Delta r_*=0.125M,\qquad
  \Delta t=0.0125M,\qquad
  T=450M.
\end{equation}
The characteristic amplitudes are extracted at
$r_{\mathrm{obs}}^*=-90M$. We use the incident window
$\mathcal{W}_{\rm in}=[0,100]M$ and the delayed-return window
$\mathcal{W}_{\rm delayed}=[300,430]M$, consistently with
Sec.~\ref{sec:ch4_flux_reflection_coefficient}. In particular, the
quantity $\mathcal{R}_{\rm delayed}$ is the observer-based
characteristic-energy ratio defined in Eq.~\eqref{eq:ch4_rdelayed}.

\begin{figure}[t]
  \centering
  \includegraphics[width=\columnwidth]
  {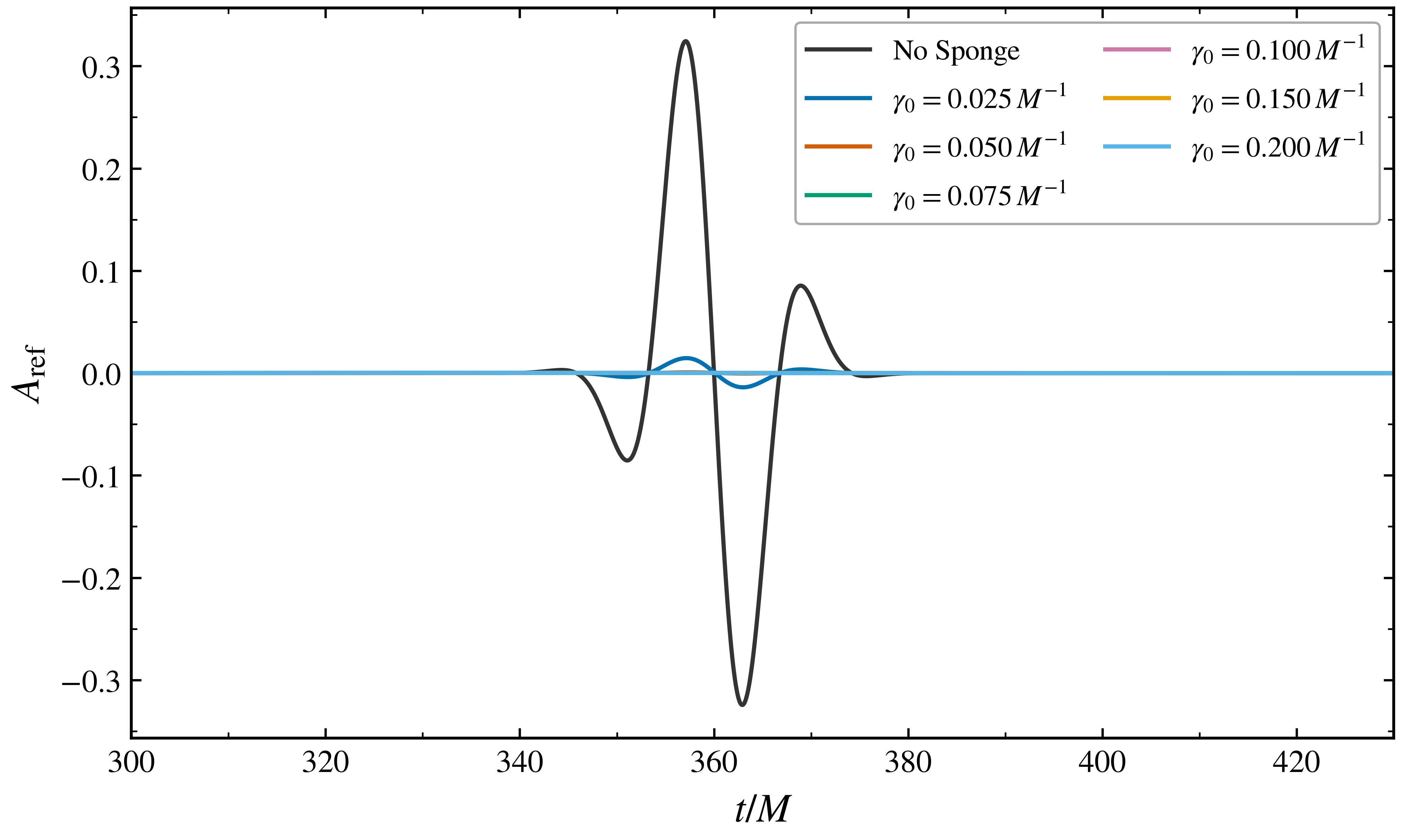}
  \caption{Delayed reflected characteristic amplitude
  $A_{\rm ref}$ at $r_{\mathrm{obs}}^*=-90M$ for the undamped evolution
  and the six Sponge damping strengths in the scan. All curves are
  shown over the same time interval and with a common vertical
  scale.}
  \label{fig:ch4_gamma_all}
\end{figure}

Figure~\ref{fig:ch4_gamma_all} compares the delayed reflected
characteristic amplitudes for the undamped evolution and all six
nonzero damping strengths. The undamped case exhibits a pronounced
delayed-return signal. Introducing the Sponge layer reduces the
amplitude of this signal substantially. The delayed signal is reduced for all nonzero damping strengths.

\begin{figure}[t]
  \centering
  \includegraphics[width=\columnwidth]
  {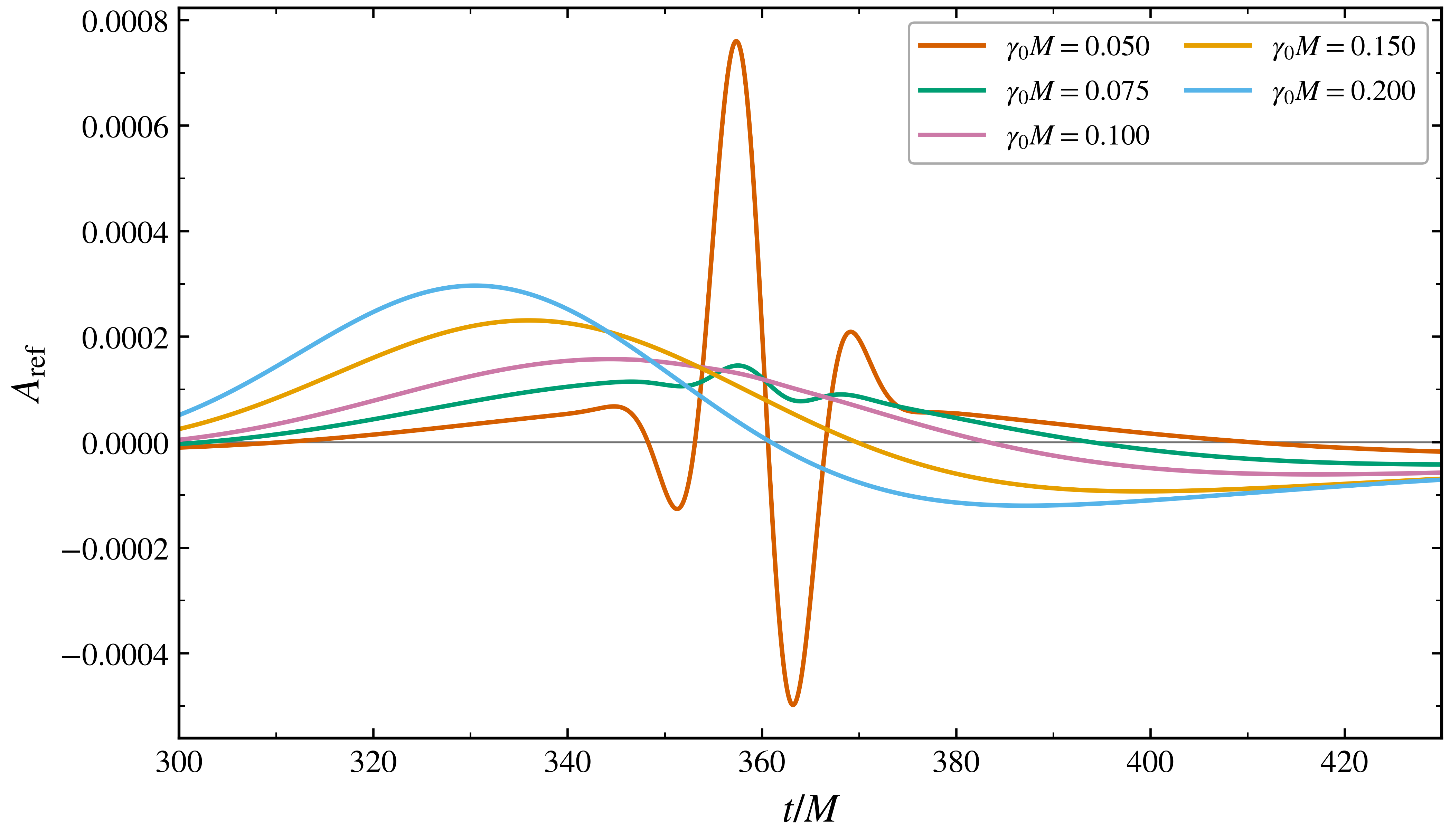}
  \caption{Delayed reflected characteristic amplitudes for the
  five Sponge evolutions with $\gamma_0M=0.050$, $0.075$, $0.100$,
  $0.150$, and $0.200$. The $\gamma_0M=0.025$ curve is omitted
  from this comparison panel so that the smaller residual signals can be more easily distinguished. 
  It is retained in the full comparison
  in Figure~\ref{fig:ch4_gamma_all}.}
  \label{fig:ch4_gamma_sponge_only}
\end{figure}

Figure~\ref{fig:ch4_gamma_sponge_only} compares the five cases
with $\gamma_0M\geq0.050$. The $\gamma_0M=0.025$ case is omitted
because its residual amplitude is larger. It remains in
Fig.~\ref{fig:ch4_gamma_all} and in the quantitative comparison
below. The residual waveform changes with damping strength.

We measure this dependence using the delayed-reflection ratio
$\mathcal{R}_{\rm delayed}$ defined in
Eq.~\eqref{eq:ch4_rdelayed}. For the undamped reference, the
calculated value is
\begin{equation}
  \mathcal{R}_{\rm delayed}^{(0)}
  =9.999999999661\times10^{-1}.
  \label{eq:ch4_gamma_rdelayed_reference}
\end{equation}
The ratios for the six nonzero damping strengths, together with
the corresponding suppression fractions, are listed in
Table~\ref{tab:ch4_gamma_scan}. The suppression fraction is
defined relative to the undamped reference using
Eq.~\eqref{eq:ch4_suppression_fraction}.

\begin{table}[t]
  \caption{Dependence of the delayed-reflection ratio on the
  maximum Sponge damping strength. The suppression fraction is
  measured relative to the undamped reference.}
  \label{tab:ch4_gamma_scan}
  \begin{ruledtabular}
    \begin{tabular}{ccc}
      $\gamma_0M$ &
      $\mathcal{R}_{\rm delayed}^{(S)}$ &
      Suppression (\%)\\
      \hline
      $0.025$ & $1.9362\times10^{-3}$ & $99.8064$\\
      $0.050$ & $4.2258\times10^{-6}$ & $99.9996$\\
      $0.075$ & $8.2035\times10^{-7}$ & $99.9999$\\
      $0.100$ & $1.4191\times10^{-6}$ & $99.9999$\\
      $0.150$ & $2.8907\times10^{-6}$ & $99.9997$\\
      $0.200$ & $4.4863\times10^{-6}$ & $99.9996$
    \end{tabular}
  \end{ruledtabular}
\end{table}

\begin{figure}[t]
  \centering
  \includegraphics[width=\columnwidth]
  {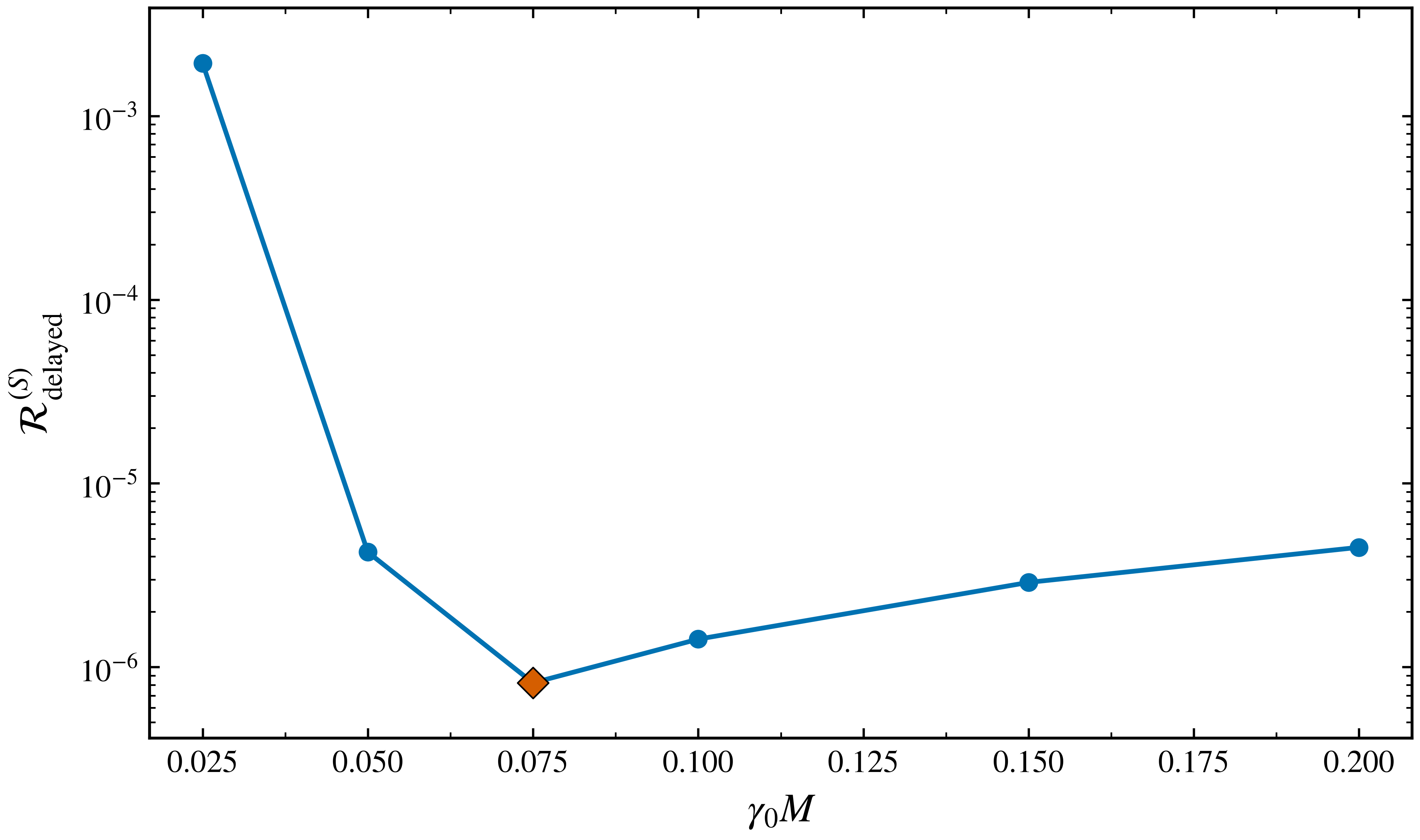}
  \caption{Delayed-reflection ratio
  $\mathcal{R}_{\rm delayed}^{(S)}$ as a function of the dimensionless
  damping strength $\gamma_0M$. The vertical axis is logarithmic.
  The diamond marks the minimum among the sampled damping
  strengths.}
  \label{fig:ch4_gamma_ratio}
\end{figure}

The parameter dependence is summarized in
Fig.~\ref{fig:ch4_gamma_ratio}. As the damping strength increases
from $\gamma_0M=0.025$ to $0.075$, the delayed-reflection ratio
decreases by more than three orders of magnitude. 
The smallest value is
\begin{equation}
  \left.\mathcal{R}_{\rm delayed}^{(S)}\right|_{\gamma_0M=0.075}
  =8.2035\times10^{-7}.
  \label{eq:ch4_gamma_minimum}
\end{equation}
Thus, $\gamma_0M=0.075$ gives the smallest delayed-reflection
ratio among the damping strengths sampled here. We note that this is the
minimum of the discrete scan, not a global optimum over all
possible values of $\gamma_0$.

The delayed-reflection ratio depends non-monotonically on
$\gamma_0$. It decreases as the damping strength rises from
$0.025M^{-1}$ to $0.075M^{-1}$, and then increases for the
larger values. The data establish this trend but do
not determine its cause. In particular, whether the increase is associated
with reflection near the Sponge entrance remains an open
question, which may provide an interesting direction for
future work.


\subsubsection{Sponge transition width}
\label{sec:ch4_transition_width}

We vary the transition-region width $w$, keeping the total
Sponge length and maximum damping strength fixed. The Sponge
occupies $-250M\leq r_*\leq-100M$, with
$L_{\mathrm{Sponge}}=150M$ and
$\gamma_0=0.075M^{-1}$. The transition interval is
$[-100M-w,-100M]$, while the remaining part of the Sponge
has the constant damping strength $\gamma_0$. Its length is
\begin{equation}
	L_{\mathrm{plateau}}=L_{\mathrm{Sponge}}-w=150M-w.
	\label{eq:ch4_plateau_length}
\end{equation}
The widths considered are
\begin{equation}
	\frac{w}{M}=25,\ 37.5,\ 50,\ 60,\ 65,\ 70,\ 75,\ 80,\ 85,\ 90,\ 100.
	\label{eq:ch4_transition_width_scan}
\end{equation}
The transition profile is the fifth-degree smoothstep function
defined in Eq.~\eqref{eq:spongeprofile}. All other calculation
parameters are the same as those used in
Sec.~\ref{sec:ch4_damping_strength}.

\begin{figure}[t]
	\centering
	\includegraphics[width=\columnwidth]
	{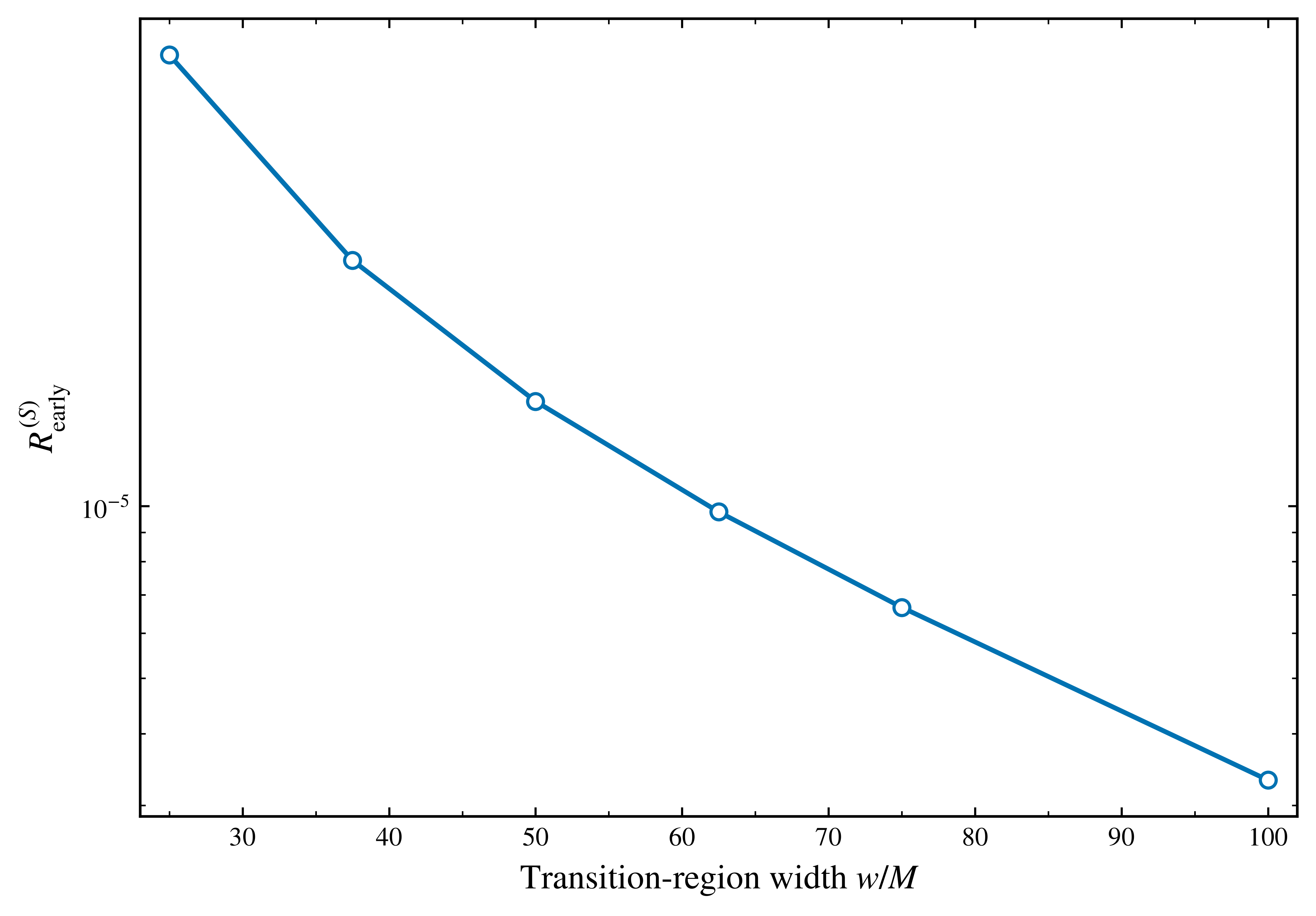}
	\caption{Early-time characteristic-energy ratio
		$\mathcal{R}_{\mathrm{early}}^{(S)}$ as a function of the transition-region
		width. The ratio is calculated at $r_{\mathrm{obs}}^*=-90M$ over
		$\mathcal{W}_{\mathrm{early}}=[50,200]M$ and normalized by the
		incident energy in $\mathcal{W}_{\mathrm{in}}=[0,100]M$.}
	\label{fig:ch4_early_response_width}
\end{figure}

We first consider the early-time response. As shown in
Fig.~\ref{fig:ch4_early_response_width},
$\mathcal{R}_{\mathrm{early}}^{(S)}$ decreases monotonically
over the range considered, from $6.15\times10^{-5}$ at $w=25M$
to $3.32\times10^{-6}$ at $w=100M$, a reduction of approximately
$94.6\%$.

\begin{figure}[t]
	\centering
	\includegraphics[width=\columnwidth]
	{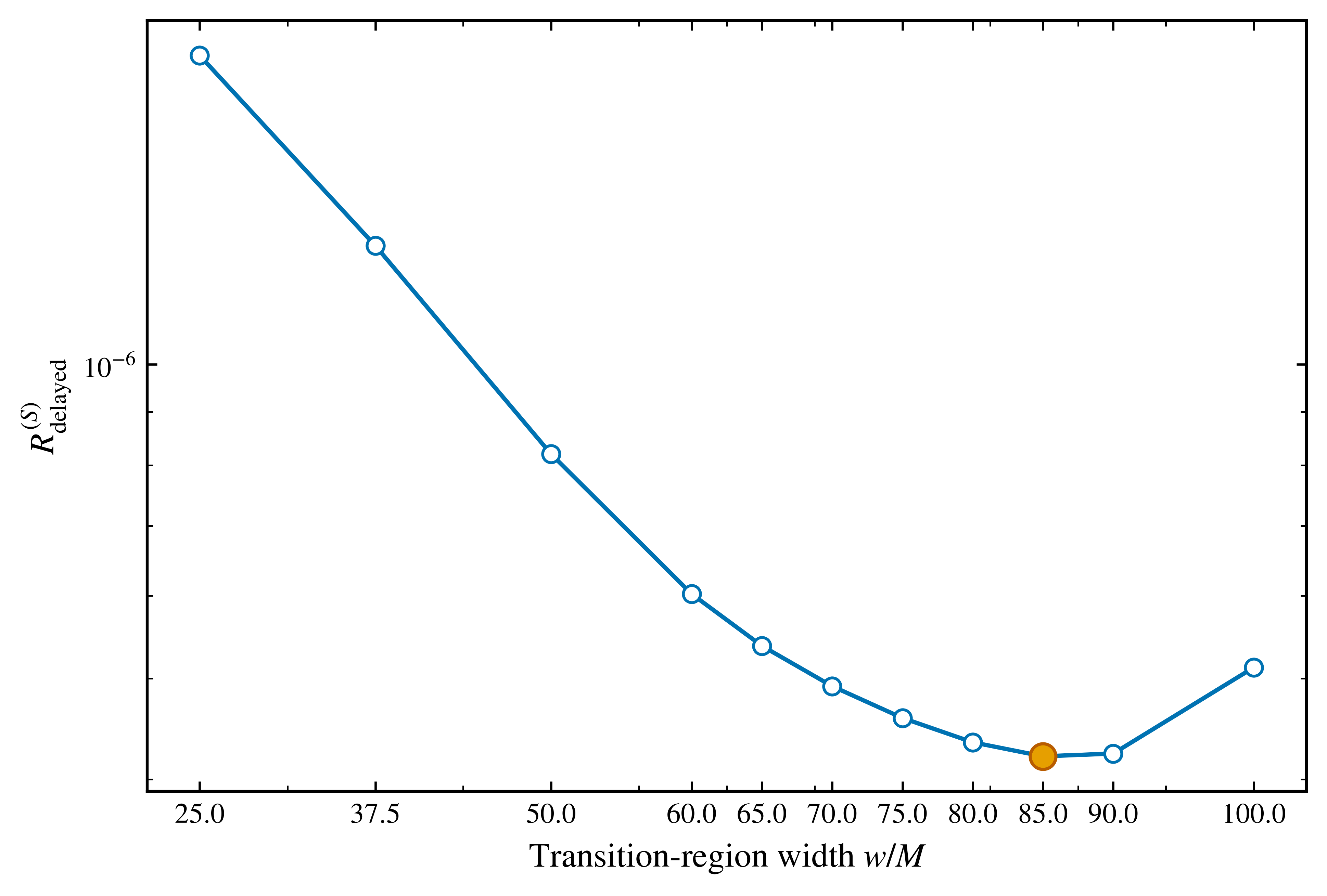}
	\caption{Delayed-return characteristic-energy ratio
		$\mathcal{R}_{\mathrm{delayed}}^{(S)}$ as a function of the transition-region
		width. The ratio is calculated over
		$\mathcal{W}_{\mathrm{delayed}}=[300,430]M$ and normalized by
		the incident energy. The marker indicates the minimum among
		the widths considered.}
	\label{fig:ch4_delayed_response_width}
\end{figure}

The delayed-return response behaves differently, as shown in
Fig.~\ref{fig:ch4_delayed_response_width}. The ratio
$\mathcal{R}_{\mathrm{delayed}}^{(S)}$ first decreases and then
increases with $w$. Its minimum among the widths considered occurs
at $w=85M$:
\begin{equation}
	\left.\mathcal{R}_{\mathrm{delayed}}^{(S)}\right|_{w=85M}
	=4.2097\times10^{-7},
	\qquad L_{\mathrm{plateau}}=65M.
	\label{eq:ch4_width_minimum}
\end{equation}
At $w=100M$, the ratio increases to approximately
$5.12\times10^{-7}$. Thus, $w=85M$ gives the lowest value
among the widths considered, but this does not establish a
continuous optimum.

The two response ratios exhibit different dependences on the
transition-region width. Increasing $w$ reduces the early-time
response throughout the range considered, whereas the
delayed-return response reaches its minimum at $w=85M$ and
increases for larger widths. These results show that the
absorption performance depends on the spatial distribution of
the damping strength within the fixed Sponge region. A wider
transition region provides a more gradual change in damping,
but also reduces the length of the constant-damping region.
Consequently, increasing the transition width does not
necessarily improve the suppression of delayed returns.

\subsubsection{Parameter Selection}
\label{sec:ch4_joint_parameters}

We consider different combinations of the maximum damping
strength $\gamma_0$ and the Sponge transition-region width
$w$. The damping strength varies from
$\gamma_0M=0.055$ to $0.125$ in steps of $0.005$, while
the transition-region width varies from $w=70M$ to
$120M$ in steps of $5M$. This gives 165 parameter
combinations. The Sponge interval is fixed at
$-250M\leq r_*\leq-100M$, and the computational
right boundary is placed at $r_*=300M$.

Among these calculations, 140 parameter combinations
satisfy both
$\mathcal R_{\mathrm{early}}^{(S)}\leq10^{-5}$ and
$\mathcal R_{\mathrm{delayed}}^{(S)}\leq10^{-5}$.
The results further show that all 104 combinations within
the following rectangular region satisfy both conditions:
\begin{equation}
	\boxed{
		0.065\leq\gamma_0M\leq0.125,
		\qquad
		85\leq w/M\leq120.
	}
	\label{eq:ch4_effective_parameter_range}
\end{equation}
The maximum values of the two energy ratios within this
region are
\begin{equation}
	\begin{aligned}
		\left(\mathcal R_{\mathrm{early}}^{(S)}\right)_{\max}
		&=9.7478\times10^{-6},\\
		\left(\mathcal R_{\mathrm{delayed}}^{(S)}\right)_{\max}
		&=8.6095\times10^{-6}.
	\end{aligned}
	\label{eq:ch4_effective_region_max}
\end{equation}
Both ratios therefore remain below $10^{-5}$ for every
calculated parameter combination in this region.

Since the delayed-return ratio without Sponge damping is
approximately unity, the minimum delayed-reflection
suppression fraction within this region is
\begin{equation}
	\begin{aligned}
		\mathcal S_{\min}
		&=
		1-
		\frac{
			\left(\mathcal R_{\mathrm{delayed}}^{(S)}\right)_{\max}
		}{
			\mathcal R_{\mathrm{delayed}}^{(0)}
		}\\
		&\simeq 99.99914\%.
	\end{aligned}
	\label{eq:ch4_effective_region_suppression}
\end{equation}

The calculations identify a range of damping strengths
and transition-region widths over which both energy ratios
remain below the specified threshold. This provides
considerable freedom in choosing the Sponge parameters
for the calculations considered here. Within this range,
the delayed-reflection suppression fraction remains above
$99.99914\%$, demonstrating the effectiveness of the Sponge
layer in suppressing delayed boundary reflections.

\section{Grid Convergence}
\label{sec:grid_reflection_comparison}

The Sponge layer suppresses boundary reflections by
attenuating perturbations propagating toward the
artificial boundary. We therefore investigate whether
this suppression can be achieved while maintaining
good grid convergence of the observer waveform.

For each Sponge parameter combination, the evolution is performed
on three spatial and temporal grids,
\begin{equation}
	\begin{aligned}
		(\Delta r_*,\Delta t)_{\rm c}
		&=(0.25M,\,0.025M),\\
		(\Delta r_*,\Delta t)_{\rm m}
		&=(0.125M,\,0.0125M),\\
		(\Delta r_*,\Delta t)_{\rm f}
		&=(0.0625M,\,0.00625M).
	\end{aligned}
	\label{eq:ch5_grid_levels}
\end{equation}
where the subscripts c, m, and f denote the coarse,
medium, and fine resolutions, respectively.
For all three resolutions, the time step is reduced
in proportion to the spatial grid spacing, keeping
$\Delta t/\Delta r_*=0.1$.
All calculations use the same computational domain,
$-250M\leq r_*\leq350M$, initial data, observer location
$r_{\mathrm{obs}}^*=-90M$, and final evolution time
$t=430M$.

To compare the observer waveforms at different resolutions, the
medium- and fine-grid waveforms are first restricted to the common
coarse-grid time samples. We then define
\begin{align}
	\delta_{\rm CM}
	&=\left\|\Psi_{\rm m}-\Psi_{\rm c}\right\|_2,
	\label{eq:ch5_delta_cm}\\
	\delta_{\rm MF}
	&=\left\|\Psi_{\rm f}-\Psi_{\rm m}\right\|_2,
	\label{eq:ch5_delta_mf}
\end{align}
where the waveforms are compared over the same
time interval and on the common time grid. The relative difference between the
medium and fine grid waveforms is
\begin{equation}
	D_{\rm MF}
	=\frac{\left\|\Psi_{\rm f}-\Psi_{\rm m}\right\|_2}
	{\left\|\Psi_{\rm f}\right\|_2},
	\qquad
	D_{\rm MF}(\%)=100D_{\rm MF}.
	\label{eq:ch5_dmf}
\end{equation}
This quantity measures the difference between two successive
resolutions.  The minimum order of grid convergence is estimated from
\begin{equation}
		p_{\rm obs}
		=\log_2\left(\frac{\delta_{\rm CM}}{\delta_{\rm MF}}\right)=3.997043.
	\label{eq:ch5_pobs}
\end{equation}
It determines how rapidly the difference between
successive grid resolutions decreases as the grid
resolution increases.
The calculated values remain close to four for all parameter
combinations considered. This is consistent with the fourth-order
spatial discretization over the three grid resolutions. Since the
estimate is based on only three finite resolutions, it represents
the observed order of grid convergence in the present calculations,
rather than a proof of asymptotic convergence for arbitrary
resolutions or evolution times.

We next compare the waveform change with the reflected characteristic
energy over different Sponge parameters. We consider 55 values of the maximum damping
strength, uniformly distributed over
\begin{equation}
	0.055\leq\gamma_0M\leq0.125,
\end{equation}
and three transition widths,
\begin{equation}
	w/M=70,\quad95,\quad120.
\end{equation}
Combining these values gives 165 Sponge parameter
combinations. Each combination is calculated on
the coarse, medium, and fine grids, giving a total
of 495 evolutions. The total Sponge length and
other numerical settings remain unchanged.

The reflected characteristic energy is calculated at the
observer using the decomposition in
Sec.~\ref{sec:ch4_characteristic_decomposition}.
We use the incident window
$\mathcal{W}_{\rm in}=[0,100]M$, the early-time window
$\mathcal{W}_{\rm early}=[50,200]M$, and the delayed-return
window $\mathcal{W}_{\rm delayed}=[300,430]M$.
The total reflected-energy ratio on the fine grid is
\begin{equation}
	\mathcal{R}_{\rm total}^{({\rm f})}
	=\mathcal{R}_{\rm early}^{({\rm f})}
	+\mathcal{R}_{\rm delayed}^{({\rm f})},
	\label{eq:ch5_rtotal}
\end{equation}
with both terms normalized by the incident characteristic
energy in $\mathcal{W}_{\rm in}$. These ratios are
finite-window measures at the observer, not global
scattering coefficients.

\begin{figure}[t]
	\centering
	\includegraphics[width=\columnwidth]
	{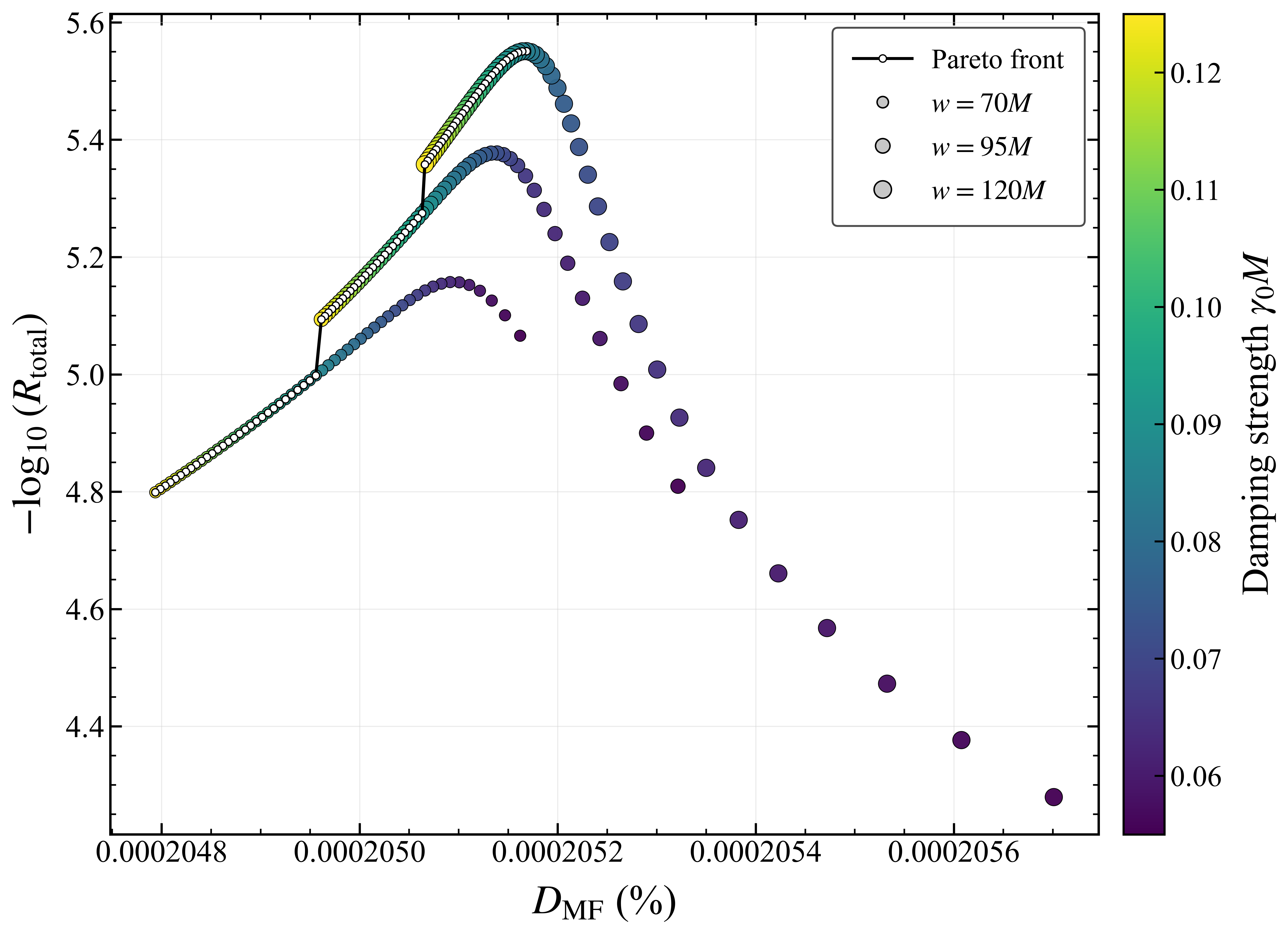}
	\caption{Medium-to-fine observer-waveform difference and total
		reflected characteristic-energy ratio for the 165 Sponge
		parameter combinations. The horizontal axis is
		$D_{\rm MF}(\%)$, and the vertical axis is
		$-\log_{10}\mathcal{R}_{\rm total}^{({\rm f})}$. The color
		represents the damping strength $\gamma_0M$, and the marker
		area represents the transition width $w$. The black curve
		indicates the Pareto front.}
	\label{fig:ch5_grid_reflection_comparison}
\end{figure}

Figure~\ref{fig:ch5_grid_reflection_comparison} presents
the results for all 165 parameter combinations.
The horizontal axis shows $D_{\rm MF}(\%)$, and the
vertical axis shows $-\log_{10}\mathcal{R}_{\rm total}^{({\rm f})}$,
with higher values indicating stronger reflection suppression.
The color and marker area represent $\gamma_0M$ and
the transition width $w$, respectively. Lines connect
points with the same transition width and serve as guides
to the parameter variation.

We compare $D_{\rm MF}$ and
$\mathcal{R}_{\rm total}^{({\rm f})}$ for all 165 parameter
combinations to examine the relationship between waveform
grid convergence and reflection suppression. The Pareto
front is obtained by simultaneously minimizing these two
quantities \cite{Deb2001}. As shown in
Figure~\ref{fig:ch5_grid_reflection_comparison},
89 parameter combinations lie on the Pareto front. The Pareto front identifies parameter combinations that are not simultaneously outperformed in both waveform difference and reflected-energy ratio.

The results show that $D_{\rm MF}$ remains nearly unchanged
across the parameter combinations, whereas
$\mathcal{R}_{\rm total}^{({\rm f})}$ varies substantially.
Thus, the reflected characteristic energy ratio can be
reduced considerably without a corresponding increase
in the medium-to-fine waveform difference. Together with
the observed convergence order close to four, these
results show that the Sponge suppresses boundary
reflections while maintaining the fourth-order
grid-convergence behavior of the observer waveform
over the parameter range considered.

\section{Conclusions}
\label{sec:conclusion}

We have investigated artificial boundary reflections in time-domain evolutions of axial Schwarzschild black hole perturbations and the effectiveness of Sponge layers in suppressing their effects.

Late-time contamination in a finite computational domain originates from perturbations reflected at the artificial boundary and subsequently returning to the observation region. By attenuating perturbations propagating toward the boundary, the Sponge reduces these returning signals while leaving the waveform in the exterior observation region nearly unchanged over the interval considered.

The reflection suppression and waveform convergence characterize two distinct aspects of the numerical performance. The characteristic-energy ratio measures the reduction of reflected components, whereas comparisons across grid resolutions quantify changes in the extracted waveform. Despite the introduction of the damping layer, the observed convergence order remains close to four over the parameter range considered. The Sponge therefore suppresses boundary reflections without compromising the expected convergence behavior of the numerical evolution.

Sponge layers thus provide an effective approach to suppressing artificial boundary reflections in finite-domain black hole perturbation calculations. Their use reduces boundary-induced contamination while preserving the numerical reliability of the extracted waveform, both of which are essential for reliable late-time evolutions.

\begin{acknowledgments}
	This work was supported in part by the National Natural Science Foundation of China under Grant No.12675072. 
\end{acknowledgments}

\bibliographystyle{apsrev4-2}
\bibliography{SpongeBH_references}

\begin{thebibliography}{38}%
\makeatletter
\providecommand \@ifxundefined [1]{%
 \@ifx{#1\undefined}
}%
\providecommand \@ifnum [1]{%
 \ifnum #1\expandafter \@firstoftwo
 \else \expandafter \@secondoftwo
 \fi
}%
\providecommand \@ifx [1]{%
 \ifx #1\expandafter \@firstoftwo
 \else \expandafter \@secondoftwo
 \fi
}%
\providecommand \natexlab [1]{#1}%
\providecommand \enquote  [1]{``#1''}%
\providecommand \bibnamefont  [1]{#1}%
\providecommand \bibfnamefont [1]{#1}%
\providecommand \citenamefont [1]{#1}%
\providecommand \href@noop [0]{\@secondoftwo}%
\providecommand \href [0]{\begingroup \@sanitize@url \@href}%
\providecommand \@href[1]{\@@startlink{#1}\@@href}%
\providecommand \@@href[1]{\endgroup#1\@@endlink}%
\providecommand \@sanitize@url [0]{\catcode `\\12\catcode `\$12\catcode
  `\&12\catcode `\#12\catcode `\^12\catcode `\_12\catcode `\%12\relax}%
\providecommand \@@startlink[1]{}%
\providecommand \@@endlink[0]{}%
\providecommand \url  [0]{\begingroup\@sanitize@url \@url }%
\providecommand \@url [1]{\endgroup\@href {#1}{\urlprefix }}%
\providecommand \urlprefix  [0]{URL }%
\providecommand \Eprint [0]{\href }%
\providecommand \doibase [0]{https://doi.org/}%
\providecommand \selectlanguage [0]{\@gobble}%
\providecommand \bibinfo  [0]{\@secondoftwo}%
\providecommand \bibfield  [0]{\@secondoftwo}%
\providecommand \translation [1]{[#1]}%
\providecommand \BibitemOpen [0]{}%
\providecommand \bibitemStop [0]{}%
\providecommand \bibitemNoStop [0]{.\EOS\space}%
\providecommand \EOS [0]{\spacefactor3000\relax}%
\providecommand \BibitemShut  [1]{\csname bibitem#1\endcsname}%
\let\auto@bib@innerbib\@empty
\bibitem [{\citenamefont {Vishveshwara}(1970)}]{Vishveshwara1970}%
  \BibitemOpen
  \bibfield  {author} {\bibinfo {author} {\bibfnamefont {C.~V.}\ \bibnamefont
  {Vishveshwara}},\ }\href {https://doi.org/10.1103/PhysRevD.1.2870} {\bibfield
   {journal} {\bibinfo  {journal} {Physical Review D}\ }\textbf {\bibinfo
  {volume} {1}},\ \bibinfo {pages} {2870} (\bibinfo {year} {1970})}\BibitemShut
  {NoStop}%
\bibitem [{\citenamefont {Gundlach}\ \emph {et~al.}(1994)\citenamefont
  {Gundlach}, \citenamefont {Price},\ and\ \citenamefont
  {Pullin}}]{GundlachPricePullin1994}%
  \BibitemOpen
  \bibfield  {author} {\bibinfo {author} {\bibfnamefont {C.}~\bibnamefont
  {Gundlach}}, \bibinfo {author} {\bibfnamefont {R.~H.}\ \bibnamefont
  {Price}},\ and\ \bibinfo {author} {\bibfnamefont {J.}~\bibnamefont
  {Pullin}},\ }\href {https://doi.org/10.1103/PhysRevD.49.883} {\bibfield
  {journal} {\bibinfo  {journal} {Physical Review D}\ }\textbf {\bibinfo
  {volume} {49}},\ \bibinfo {pages} {883} (\bibinfo {year} {1994})}\BibitemShut
  {NoStop}%
\bibitem [{\citenamefont {Kokkotas}\ and\ \citenamefont
  {Schmidt}(1999)}]{KokkotasSchmidt1999}%
  \BibitemOpen
  \bibfield  {author} {\bibinfo {author} {\bibfnamefont {K.~D.}\ \bibnamefont
  {Kokkotas}}\ and\ \bibinfo {author} {\bibfnamefont {B.~G.}\ \bibnamefont
  {Schmidt}},\ }\href {https://doi.org/10.12942/lrr-1999-2} {\bibfield
  {journal} {\bibinfo  {journal} {Living Reviews in Relativity}\ }\textbf
  {\bibinfo {volume} {2}},\ \bibinfo {pages} {2} (\bibinfo {year}
  {1999})}\BibitemShut {NoStop}%
\bibitem [{\citenamefont {Nollert}(1999)}]{Nollert1999}%
  \BibitemOpen
  \bibfield  {author} {\bibinfo {author} {\bibfnamefont {H.-P.}\ \bibnamefont
  {Nollert}},\ }\href {https://doi.org/10.1088/0264-9381/16/12/201} {\bibfield
  {journal} {\bibinfo  {journal} {Classical and Quantum Gravity}\ }\textbf
  {\bibinfo {volume} {16}},\ \bibinfo {pages} {R159} (\bibinfo {year}
  {1999})}\BibitemShut {NoStop}%
\bibitem [{\citenamefont {Berti}\ \emph {et~al.}(2009)\citenamefont {Berti},
  \citenamefont {Cardoso},\ and\ \citenamefont
  {Starinets}}]{BertiCardosoStarinets2009}%
  \BibitemOpen
  \bibfield  {author} {\bibinfo {author} {\bibfnamefont {E.}~\bibnamefont
  {Berti}}, \bibinfo {author} {\bibfnamefont {V.}~\bibnamefont {Cardoso}},\
  and\ \bibinfo {author} {\bibfnamefont {A.~O.}\ \bibnamefont {Starinets}},\
  }\href {https://doi.org/10.1088/0264-9381/26/16/163001} {\bibfield  {journal}
  {\bibinfo  {journal} {Classical and Quantum Gravity}\ }\textbf {\bibinfo
  {volume} {26}},\ \bibinfo {pages} {163001} (\bibinfo {year}
  {2009})}\BibitemShut {NoStop}%
\bibitem [{\citenamefont {Konoplya}\ and\ \citenamefont
  {Zhidenko}(2011)}]{KonoplyaZhidenko2011}%
  \BibitemOpen
  \bibfield  {author} {\bibinfo {author} {\bibfnamefont {R.~A.}\ \bibnamefont
  {Konoplya}}\ and\ \bibinfo {author} {\bibfnamefont {A.}~\bibnamefont
  {Zhidenko}},\ }\href {https://doi.org/10.1103/RevModPhys.83.793} {\bibfield
  {journal} {\bibinfo  {journal} {Reviews of Modern Physics}\ }\textbf
  {\bibinfo {volume} {83}},\ \bibinfo {pages} {793} (\bibinfo {year}
  {2011})}\BibitemShut {NoStop}%
\bibitem [{\citenamefont {Berti}\ \emph {et~al.}(2026)\citenamefont {Berti},
  \citenamefont {Cardoso}, \citenamefont {Carullo} \emph {et~al.}}]{Berti2026}%
  \BibitemOpen
  \bibfield  {author} {\bibinfo {author} {\bibfnamefont {E.}~\bibnamefont
  {Berti}}, \bibinfo {author} {\bibfnamefont {V.}~\bibnamefont {Cardoso}},
  \bibinfo {author} {\bibfnamefont {G.}~\bibnamefont {Carullo}}, \emph
  {et~al.},\ }\href {https://doi.org/10.1088/1361-6382/ae59e2} {\bibfield
  {journal} {\bibinfo  {journal} {Classical and Quantum Gravity}\ }\textbf
  {\bibinfo {volume} {43}},\ \bibinfo {pages} {123001} (\bibinfo {year}
  {2026})}\BibitemShut {NoStop}%
\bibitem [{\citenamefont {Clayton}\ and\ \citenamefont
  {Engquist}(1977)}]{ClaytonEngquist1977}%
  \BibitemOpen
  \bibfield  {author} {\bibinfo {author} {\bibfnamefont {R.}~\bibnamefont
  {Clayton}}\ and\ \bibinfo {author} {\bibfnamefont {B.}~\bibnamefont
  {Engquist}},\ }\href {https://doi.org/10.1785/BSSA0670061529} {\bibfield
  {journal} {\bibinfo  {journal} {Bulletin of the Seismological Society of
  America}\ }\textbf {\bibinfo {volume} {67}},\ \bibinfo {pages} {1529}
  (\bibinfo {year} {1977})}\BibitemShut {NoStop}%
\bibitem [{\citenamefont {Kahana}\ \emph {et~al.}(2022)\citenamefont {Kahana},
  \citenamefont {Smith}, \citenamefont {Turkel},\ and\ \citenamefont
  {Tsynkov}}]{KahanaSmithTurkelTsynkov2022}%
  \BibitemOpen
  \bibfield  {author} {\bibinfo {author} {\bibfnamefont {A.}~\bibnamefont
  {Kahana}}, \bibinfo {author} {\bibfnamefont {F.}~\bibnamefont {Smith}},
  \bibinfo {author} {\bibfnamefont {E.}~\bibnamefont {Turkel}},\ and\ \bibinfo
  {author} {\bibfnamefont {S.}~\bibnamefont {Tsynkov}},\ }\href
  {https://doi.org/10.1016/j.jcp.2022.111161} {\bibfield  {journal} {\bibinfo
  {journal} {Journal of Computational Physics}\ }\textbf {\bibinfo {volume}
  {460}},\ \bibinfo {pages} {111161} (\bibinfo {year} {2022})}\BibitemShut
  {NoStop}%
\bibitem [{\citenamefont {Ma}\ \emph {et~al.}(2025)\citenamefont {Ma},
  \citenamefont {Scheel}, \citenamefont {Moxon}, \citenamefont {Nelli},
  \citenamefont {Deppe}, \citenamefont {Kidder}, \citenamefont {Throwe},\ and\
  \citenamefont {Vu}}]{Ma2025CCM}%
  \BibitemOpen
  \bibfield  {author} {\bibinfo {author} {\bibfnamefont {S.}~\bibnamefont
  {Ma}}, \bibinfo {author} {\bibfnamefont {M.~A.}\ \bibnamefont {Scheel}},
  \bibinfo {author} {\bibfnamefont {J.}~\bibnamefont {Moxon}}, \bibinfo
  {author} {\bibfnamefont {K.~C.}\ \bibnamefont {Nelli}}, \bibinfo {author}
  {\bibfnamefont {N.}~\bibnamefont {Deppe}}, \bibinfo {author} {\bibfnamefont
  {L.~E.}\ \bibnamefont {Kidder}}, \bibinfo {author} {\bibfnamefont
  {W.}~\bibnamefont {Throwe}},\ and\ \bibinfo {author} {\bibfnamefont {N.~L.}\
  \bibnamefont {Vu}},\ }\href {https://doi.org/10.1103/jd26-8q5w} {\bibfield
  {journal} {\bibinfo  {journal} {Physical Review D}\ }\textbf {\bibinfo
  {volume} {112}},\ \bibinfo {pages} {024003} (\bibinfo {year}
  {2025})}\BibitemShut {NoStop}%
\bibitem [{\citenamefont {Sun}\ \emph {et~al.}(2026)\citenamefont {Sun},
  \citenamefont {Ma}, \citenamefont {Scheel},\ and\ \citenamefont
  {Teukolsky}}]{SunMaScheelTeukolsky2026}%
  \BibitemOpen
  \bibfield  {author} {\bibinfo {author} {\bibfnamefont {D.}~\bibnamefont
  {Sun}}, \bibinfo {author} {\bibfnamefont {S.}~\bibnamefont {Ma}}, \bibinfo
  {author} {\bibfnamefont {M.~A.}\ \bibnamefont {Scheel}},\ and\ \bibinfo
  {author} {\bibfnamefont {S.~A.}\ \bibnamefont {Teukolsky}},\ }\href
  {https://doi.org/10.1103/b1cd-qysb} {\bibfield  {journal} {\bibinfo
  {journal} {Physical Review D}\ }\textbf {\bibinfo {volume} {113}},\ \bibinfo
  {pages} {044016} (\bibinfo {year} {2026})}\BibitemShut {NoStop}%
\bibitem [{\citenamefont {Reynolds}(1978)}]{Reynolds1978}%
  \BibitemOpen
  \bibfield  {author} {\bibinfo {author} {\bibfnamefont {A.~C.}\ \bibnamefont
  {Reynolds}},\ }\href {https://doi.org/10.1190/1.1440881} {\bibfield
  {journal} {\bibinfo  {journal} {Geophysics}\ }\textbf {\bibinfo {volume}
  {43}},\ \bibinfo {pages} {1099} (\bibinfo {year} {1978})}\BibitemShut
  {NoStop}%
\bibitem [{\citenamefont {Cerjan}\ \emph {et~al.}(1985)\citenamefont {Cerjan},
  \citenamefont {Kosloff}, \citenamefont {Kosloff},\ and\ \citenamefont
  {Reshef}}]{Cerjan1985}%
  \BibitemOpen
  \bibfield  {author} {\bibinfo {author} {\bibfnamefont {C.}~\bibnamefont
  {Cerjan}}, \bibinfo {author} {\bibfnamefont {D.}~\bibnamefont {Kosloff}},
  \bibinfo {author} {\bibfnamefont {R.}~\bibnamefont {Kosloff}},\ and\ \bibinfo
  {author} {\bibfnamefont {M.}~\bibnamefont {Reshef}},\ }\href
  {https://doi.org/10.1190/1.1441945} {\bibfield  {journal} {\bibinfo
  {journal} {Geophysics}\ }\textbf {\bibinfo {volume} {50}},\ \bibinfo {pages}
  {705} (\bibinfo {year} {1985})}\BibitemShut {NoStop}%
\bibitem [{\citenamefont {Compani-Tabrizi}(1986)}]{CompaniTabrizi1986}%
  \BibitemOpen
  \bibfield  {author} {\bibinfo {author} {\bibfnamefont {B.}~\bibnamefont
  {Compani-Tabrizi}},\ }\href {https://doi.org/10.1190/1.1442071} {\bibfield
  {journal} {\bibinfo  {journal} {Geophysics}\ }\textbf {\bibinfo {volume}
  {51}},\ \bibinfo {pages} {2185} (\bibinfo {year} {1986})}\BibitemShut
  {NoStop}%
\bibitem [{\citenamefont {Kosloff}\ and\ \citenamefont
  {Kosloff}(1986)}]{KosloffKosloff1986}%
  \BibitemOpen
  \bibfield  {author} {\bibinfo {author} {\bibfnamefont {R.}~\bibnamefont
  {Kosloff}}\ and\ \bibinfo {author} {\bibfnamefont {D.}~\bibnamefont
  {Kosloff}},\ }\href {https://doi.org/10.1016/0021-9991(86)90199-3} {\bibfield
   {journal} {\bibinfo  {journal} {Journal of Computational Physics}\ }\textbf
  {\bibinfo {volume} {63}},\ \bibinfo {pages} {363} (\bibinfo {year}
  {1986})}\BibitemShut {NoStop}%
\bibitem [{\citenamefont {Sochacki}\ \emph {et~al.}(1987)\citenamefont
  {Sochacki}, \citenamefont {Kubichek}, \citenamefont {George}, \citenamefont
  {Fletcher},\ and\ \citenamefont {Smithson}}]{Sochacki1987}%
  \BibitemOpen
  \bibfield  {author} {\bibinfo {author} {\bibfnamefont {J.}~\bibnamefont
  {Sochacki}}, \bibinfo {author} {\bibfnamefont {R.}~\bibnamefont {Kubichek}},
  \bibinfo {author} {\bibfnamefont {J.}~\bibnamefont {George}}, \bibinfo
  {author} {\bibfnamefont {W.~R.}\ \bibnamefont {Fletcher}},\ and\ \bibinfo
  {author} {\bibfnamefont {S.~B.}\ \bibnamefont {Smithson}},\ }\href
  {https://doi.org/10.1190/1.1442241} {\bibfield  {journal} {\bibinfo
  {journal} {Geophysics}\ }\textbf {\bibinfo {volume} {52}},\ \bibinfo {pages}
  {60} (\bibinfo {year} {1987})}\BibitemShut {NoStop}%
\bibitem [{\citenamefont {Liu}\ and\ \citenamefont {Sen}(2010)}]{LiuSen2010}%
  \BibitemOpen
  \bibfield  {author} {\bibinfo {author} {\bibfnamefont {Y.}~\bibnamefont
  {Liu}}\ and\ \bibinfo {author} {\bibfnamefont {M.~K.}\ \bibnamefont {Sen}},\
  }\href {https://doi.org/10.1190/1.3295447} {\bibfield  {journal} {\bibinfo
  {journal} {Geophysics}\ }\textbf {\bibinfo {volume} {75}},\ \bibinfo {pages}
  {A1} (\bibinfo {year} {2010})}\BibitemShut {NoStop}%
\bibitem [{\citenamefont {Liu}\ and\ \citenamefont {Sen}(2012)}]{LiuSen2012}%
  \BibitemOpen
  \bibfield  {author} {\bibinfo {author} {\bibfnamefont {Y.}~\bibnamefont
  {Liu}}\ and\ \bibinfo {author} {\bibfnamefont {M.~K.}\ \bibnamefont {Sen}},\
  }\href {https://doi.org/10.1111/j.1365-2478.2011.01051.x} {\bibfield
  {journal} {\bibinfo  {journal} {Geophysical Prospecting}\ }\textbf {\bibinfo
  {volume} {60}},\ \bibinfo {pages} {1114} (\bibinfo {year}
  {2012})}\BibitemShut {NoStop}%
\bibitem [{\citenamefont {Dolci}\ \emph {et~al.}(2022)\citenamefont {Dolci},
  \citenamefont {Silva}, \citenamefont {Peixoto},\ and\ \citenamefont
  {Volpe}}]{Dolci2022}%
  \BibitemOpen
  \bibfield  {author} {\bibinfo {author} {\bibfnamefont {D.~I.}\ \bibnamefont
  {Dolci}}, \bibinfo {author} {\bibfnamefont {F.~A.~G.}\ \bibnamefont {Silva}},
  \bibinfo {author} {\bibfnamefont {P.~S.}\ \bibnamefont {Peixoto}},\ and\
  \bibinfo {author} {\bibfnamefont {E.~V.}\ \bibnamefont {Volpe}},\ }\href
  {https://doi.org/10.5194/gmd-15-5857-2022} {\bibfield  {journal} {\bibinfo
  {journal} {Geoscientific Model Development}\ }\textbf {\bibinfo {volume}
  {15}},\ \bibinfo {pages} {5857} (\bibinfo {year} {2022})}\BibitemShut
  {NoStop}%
\bibitem [{\citenamefont {Berenger}(1994)}]{Berenger1994}%
  \BibitemOpen
  \bibfield  {author} {\bibinfo {author} {\bibfnamefont {J.-P.}\ \bibnamefont
  {Berenger}},\ }\href {https://doi.org/10.1006/jcph.1994.1159} {\bibfield
  {journal} {\bibinfo  {journal} {Journal of Computational Physics}\ }\textbf
  {\bibinfo {volume} {114}},\ \bibinfo {pages} {185} (\bibinfo {year}
  {1994})}\BibitemShut {NoStop}%
\bibitem [{\citenamefont {Komatitsch}\ and\ \citenamefont
  {Martin}(2007)}]{KomatitschMartin2007}%
  \BibitemOpen
  \bibfield  {author} {\bibinfo {author} {\bibfnamefont {D.}~\bibnamefont
  {Komatitsch}}\ and\ \bibinfo {author} {\bibfnamefont {R.}~\bibnamefont
  {Martin}},\ }\href {https://doi.org/10.1190/1.2757586} {\bibfield  {journal}
  {\bibinfo  {journal} {Geophysics}\ }\textbf {\bibinfo {volume} {72}},\
  \bibinfo {pages} {SM155} (\bibinfo {year} {2007})}\BibitemShut {NoStop}%
\bibitem [{\citenamefont {Lau}(2004{\natexlab{a}})}]{Lau2004JCP}%
  \BibitemOpen
  \bibfield  {author} {\bibinfo {author} {\bibfnamefont {S.~R.}\ \bibnamefont
  {Lau}},\ }\href {https://doi.org/10.1016/j.jcp.2004.05.013} {\bibfield
  {journal} {\bibinfo  {journal} {Journal of Computational Physics}\ }\textbf
  {\bibinfo {volume} {199}},\ \bibinfo {pages} {376} (\bibinfo {year}
  {2004}{\natexlab{a}})}\BibitemShut {NoStop}%
\bibitem [{\citenamefont {Lau}(2004{\natexlab{b}})}]{Lau2004CQG}%
  \BibitemOpen
  \bibfield  {author} {\bibinfo {author} {\bibfnamefont {S.~R.}\ \bibnamefont
  {Lau}},\ }\href {https://doi.org/10.1088/0264-9381/21/17/008} {\bibfield
  {journal} {\bibinfo  {journal} {Classical and Quantum Gravity}\ }\textbf
  {\bibinfo {volume} {21}},\ \bibinfo {pages} {4147} (\bibinfo {year}
  {2004}{\natexlab{b}})}\BibitemShut {NoStop}%
\bibitem [{\citenamefont {Novak}\ and\ \citenamefont
  {Bonazzola}(2004)}]{NovakBonazzola2004}%
  \BibitemOpen
  \bibfield  {author} {\bibinfo {author} {\bibfnamefont {J.}~\bibnamefont
  {Novak}}\ and\ \bibinfo {author} {\bibfnamefont {S.}~\bibnamefont
  {Bonazzola}},\ }\href {https://doi.org/10.1016/j.jcp.2003.11.027} {\bibfield
  {journal} {\bibinfo  {journal} {Journal of Computational Physics}\ }\textbf
  {\bibinfo {volume} {197}},\ \bibinfo {pages} {186} (\bibinfo {year}
  {2004})}\BibitemShut {NoStop}%
\bibitem [{\citenamefont {Allen}\ \emph {et~al.}(2004)\citenamefont {Allen},
  \citenamefont {Buckmiller}, \citenamefont {Burko},\ and\ \citenamefont
  {Price}}]{AllenEtAl2004}%
  \BibitemOpen
  \bibfield  {author} {\bibinfo {author} {\bibfnamefont {E.~W.}\ \bibnamefont
  {Allen}}, \bibinfo {author} {\bibfnamefont {E.}~\bibnamefont {Buckmiller}},
  \bibinfo {author} {\bibfnamefont {L.~M.}\ \bibnamefont {Burko}},\ and\
  \bibinfo {author} {\bibfnamefont {R.~H.}\ \bibnamefont {Price}},\ }\href
  {https://doi.org/10.1103/PhysRevD.70.044038} {\bibfield  {journal} {\bibinfo
  {journal} {Physical Review D}\ }\textbf {\bibinfo {volume} {70}},\ \bibinfo
  {pages} {044038} (\bibinfo {year} {2004})}\BibitemShut {NoStop}%
\bibitem [{\citenamefont {Buchman}\ \emph {et~al.}(2024)\citenamefont
  {Buchman}, \citenamefont {Duez}, \citenamefont {Morales}, \citenamefont
  {Scheel}, \citenamefont {Kostersitz}, \citenamefont {Evans},\ and\
  \citenamefont {Mitman}}]{BuchmanEtAl2024}%
  \BibitemOpen
  \bibfield  {author} {\bibinfo {author} {\bibfnamefont {L.~T.}\ \bibnamefont
  {Buchman}}, \bibinfo {author} {\bibfnamefont {M.~D.}\ \bibnamefont {Duez}},
  \bibinfo {author} {\bibfnamefont {M.}~\bibnamefont {Morales}}, \bibinfo
  {author} {\bibfnamefont {M.~A.}\ \bibnamefont {Scheel}}, \bibinfo {author}
  {\bibfnamefont {T.~M.}\ \bibnamefont {Kostersitz}}, \bibinfo {author}
  {\bibfnamefont {A.~M.}\ \bibnamefont {Evans}},\ and\ \bibinfo {author}
  {\bibfnamefont {K.}~\bibnamefont {Mitman}},\ }\href
  {https://doi.org/10.1088/1361-6382/ad65af} {\bibfield  {journal} {\bibinfo
  {journal} {Classical and Quantum Gravity}\ }\textbf {\bibinfo {volume}
  {41}},\ \bibinfo {pages} {175011} (\bibinfo {year} {2024})}\BibitemShut
  {NoStop}%
\bibitem [{\citenamefont {Rinne}\ \emph {et~al.}(2007)\citenamefont {Rinne},
  \citenamefont {Lindblom},\ and\ \citenamefont
  {Scheel}}]{RinneLindblomScheel2007}%
  \BibitemOpen
  \bibfield  {author} {\bibinfo {author} {\bibfnamefont {O.}~\bibnamefont
  {Rinne}}, \bibinfo {author} {\bibfnamefont {L.}~\bibnamefont {Lindblom}},\
  and\ \bibinfo {author} {\bibfnamefont {M.~A.}\ \bibnamefont {Scheel}},\
  }\href {https://doi.org/10.1088/0264-9381/24/16/006} {\bibfield  {journal}
  {\bibinfo  {journal} {Classical and Quantum Gravity}\ }\textbf {\bibinfo
  {volume} {24}},\ \bibinfo {pages} {4053} (\bibinfo {year}
  {2007})}\BibitemShut {NoStop}%
\bibitem [{\citenamefont {Regge}\ and\ \citenamefont
  {Wheeler}(1957)}]{ReggeWheeler1957}%
  \BibitemOpen
  \bibfield  {author} {\bibinfo {author} {\bibfnamefont {T.}~\bibnamefont
  {Regge}}\ and\ \bibinfo {author} {\bibfnamefont {J.~A.}\ \bibnamefont
  {Wheeler}},\ }\href {https://doi.org/10.1103/PhysRev.108.1063} {\bibfield
  {journal} {\bibinfo  {journal} {Physical Review}\ }\textbf {\bibinfo {volume}
  {108}},\ \bibinfo {pages} {1063} (\bibinfo {year} {1957})}\BibitemShut
  {NoStop}%
\bibitem [{\citenamefont {Martel}\ and\ \citenamefont
  {Poisson}(2005)}]{MartelPoisson2005}%
  \BibitemOpen
  \bibfield  {author} {\bibinfo {author} {\bibfnamefont {K.}~\bibnamefont
  {Martel}}\ and\ \bibinfo {author} {\bibfnamefont {E.}~\bibnamefont
  {Poisson}},\ }\href {https://doi.org/10.1103/PhysRevD.71.104003} {\bibfield
  {journal} {\bibinfo  {journal} {Physical Review D}\ }\textbf {\bibinfo
  {volume} {71}},\ \bibinfo {pages} {104003} (\bibinfo {year}
  {2005})}\BibitemShut {NoStop}%
\bibitem [{\citenamefont {Chandrasekhar}(1983)}]{Chandrasekhar1983}%
  \BibitemOpen
  \bibfield  {author} {\bibinfo {author} {\bibfnamefont {S.}~\bibnamefont
  {Chandrasekhar}},\ }\href@noop {} {\emph {\bibinfo {title} {The Mathematical
  Theory of Black Holes}}}\ (\bibinfo  {publisher} {Oxford University Press},\
  \bibinfo {address} {Oxford},\ \bibinfo {year} {1983})\BibitemShut {NoStop}%
\bibitem [{\citenamefont {Svyatkovskyy~Kholyavka}\ \emph
  {et~al.}(2026)\citenamefont {Svyatkovskyy~Kholyavka}, \citenamefont
  {León~Vega}, \citenamefont {Jiménez~Forteza},\ and\ \citenamefont
  {Datta}}]{Svyatkovskyy2026}%
  \BibitemOpen
  \bibfield  {author} {\bibinfo {author} {\bibfnamefont {A.}~\bibnamefont
  {Svyatkovskyy~Kholyavka}}, \bibinfo {author} {\bibfnamefont {J.~A.}\
  \bibnamefont {León~Vega}}, \bibinfo {author} {\bibfnamefont
  {X.}~\bibnamefont {Jiménez~Forteza}},\ and\ \bibinfo {author} {\bibfnamefont
  {S.}~\bibnamefont {Datta}},\ }\href@noop {} {\  (\bibinfo {year} {2026})},\
  \Eprint {https://arxiv.org/abs/2605.24704} {arXiv:2605.24704 [gr-qc]}
  \BibitemShut {NoStop}%
\bibitem [{\citenamefont {Perlin}(2002)}]{Perlin2002}%
  \BibitemOpen
  \bibfield  {author} {\bibinfo {author} {\bibfnamefont {K.}~\bibnamefont
  {Perlin}},\ }\href {https://doi.org/10.1145/566654.566636} {\bibfield
  {journal} {\bibinfo  {journal} {ACM Transactions on Graphics}\ }\textbf
  {\bibinfo {volume} {21}},\ \bibinfo {pages} {681} (\bibinfo {year}
  {2002})}\BibitemShut {NoStop}%
\bibitem [{\citenamefont {LeVeque}(2007)}]{LeVeque2007}%
  \BibitemOpen
  \bibfield  {author} {\bibinfo {author} {\bibfnamefont {R.~J.}\ \bibnamefont
  {LeVeque}},\ }\href {https://doi.org/10.1137/1.9780898717839} {\emph
  {\bibinfo {title} {Finite Difference Methods for Ordinary and Partial
  Differential Equations: Steady-State and Time-Dependent Problems}}}\
  (\bibinfo  {publisher} {Society for Industrial and Applied Mathematics},\
  \bibinfo {address} {Philadelphia},\ \bibinfo {year} {2007})\BibitemShut
  {NoStop}%
\bibitem [{\citenamefont {Fornberg}(1988)}]{Fornberg1988}%
  \BibitemOpen
  \bibfield  {author} {\bibinfo {author} {\bibfnamefont {B.}~\bibnamefont
  {Fornberg}},\ }\href {https://doi.org/10.1090/S0025-5718-1988-0935077-0}
  {\bibfield  {journal} {\bibinfo  {journal} {Mathematics of Computation}\
  }\textbf {\bibinfo {volume} {51}},\ \bibinfo {pages} {699} (\bibinfo {year}
  {1988})}\BibitemShut {NoStop}%
\bibitem [{\citenamefont {Davis}(1975)}]{Davis1975}%
  \BibitemOpen
  \bibfield  {author} {\bibinfo {author} {\bibfnamefont {P.~J.}\ \bibnamefont
  {Davis}},\ }\href@noop {} {\emph {\bibinfo {title} {Interpolation and
  Approximation}}}\ (\bibinfo  {publisher} {Dover Publications},\ \bibinfo
  {address} {New York},\ \bibinfo {year} {1975})\BibitemShut {NoStop}%
\bibitem [{\citenamefont {Kutta}(1901)}]{Kutta1901}%
  \BibitemOpen
  \bibfield  {author} {\bibinfo {author} {\bibfnamefont {W.}~\bibnamefont
  {Kutta}},\ }\href@noop {} {\bibfield  {journal} {\bibinfo  {journal}
  {Zeitschrift f{\"u}r Mathematik und Physik}\ }\textbf {\bibinfo {volume}
  {46}},\ \bibinfo {pages} {435} (\bibinfo {year} {1901})}\BibitemShut
  {NoStop}%
\bibitem [{\citenamefont {Butcher}(1963)}]{Butcher1963}%
  \BibitemOpen
  \bibfield  {author} {\bibinfo {author} {\bibfnamefont {J.~C.}\ \bibnamefont
  {Butcher}},\ }\href {https://doi.org/10.1017/S1446788700027932} {\bibfield
  {journal} {\bibinfo  {journal} {Journal of the Australian Mathematical
  Society}\ }\textbf {\bibinfo {volume} {3}},\ \bibinfo {pages} {185} (\bibinfo
  {year} {1963})}\BibitemShut {NoStop}%
\bibitem [{\citenamefont {Deb}(2001)}]{Deb2001}%
  \BibitemOpen
  \bibfield  {author} {\bibinfo {author} {\bibfnamefont {K.}~\bibnamefont
  {Deb}},\ }\href@noop {} {\emph {\bibinfo {title} {Multi-Objective
  Optimization Using Evolutionary Algorithms}}}\ (\bibinfo  {publisher} {John
  Wiley and Sons},\ \bibinfo {address} {Chichester},\ \bibinfo {year}
  {2001})\BibitemShut {NoStop}%
\end{thebibliography}%

\end{document}